\documentclass[conference]{IEEEtran}
\IEEEoverridecommandlockouts
\usepackage{amsmath,amssymb,amsthm}
\usepackage{cite}
\usepackage{xcolor}
\usepackage{tikz}
\usetikzlibrary{arrows.meta,decorations.pathreplacing,calc}
\usepackage{pgfplots}
\pgfplotsset{compat=1.18}

\definecolor{fcS}{HTML}{1F3F99}
\definecolor{fcA}{HTML}{B2182B}
\definecolor{fcL}{HTML}{D95F02}
\definecolor{fcInk}{HTML}{2B2B2B}
\definecolor{fcMid}{HTML}{707070}
\definecolor{fcO}{HTML}{0F7C8A}
\definecolor{fcG}{HTML}{B8860B}
\definecolor{citepurple}{HTML}{7B1FA2}

\newtheorem{theorem}{Theorem}
\newtheorem{lemma}{Lemma}
\newtheorem{remark}{Remark}
\newcommand{\E}{\mathbb{E}}

\makeatletter
\def\@cite#1#2{\leavevmode\cite@adjust{\color{citepurple}\citeleft{#1\if@tempswa\@safe@activesfalse\citemid{#2}\fi\spacefactor\@m}\citeright}\@restore@auxhandle}
\makeatother

\begin{document}

\title{Information Freshness on the Light Cone}

\author{\IEEEauthorblockN{Aimin Li\textsuperscript{$\ast$},~\IEEEmembership{Member,~IEEE}, Yuang Chen\textsuperscript{$\ast$}, Elif Uysal\textsuperscript{$\dagger$},~\IEEEmembership{Fellow,~IEEE}, and Mikael Skoglund\textsuperscript{$\ast$},~\IEEEmembership{Fellow,~IEEE}}
\IEEEauthorblockA{\textsuperscript{$\ast$}Division of Information Science and Engineering, KTH Royal Institute of Technology, Stockholm, Sweden\\
\textsuperscript{$\dagger$}Department of Electrical and Electronics Engineering, Middle East Technical University, Ankara, T\"urkiye\\
Email: \{aiminl, yuangc, skoglund\}@kth.se, uelif@metu.edu.tr}
}

\IEEEaftertitletext{\vspace{-\baselineskip}}
\maketitle

\begin{abstract}
We study status updating between terminals in relative motion. Observers passing the receiver can disagree on what is happening \emph{now} at the source, so the classical age of information depends on the reference frame and can differ by any factor. We therefore measure freshness by \emph{causality} rather than \emph{simultaneity}: the \emph{causal age} is the time on the receiver's clock since its freshest decoded update could first have arrived. Both instants are read on one clock, so all observers agree on this age. Status updating then becomes a single-server queue, without clock synchronization. Over a Gaussian channel whose rate varies slowly with the Doppler shift alone, we prove that even perfect foresight is worthless on long trips: zero-wait updating asymptotically minimizes the mean age and, more strongly, the fraction of time above every threshold. In the twin paradox, the traveler, Bob, ages less than his twin, Alice. We show that his information also ages less: on long trips at equal power, he receives both more bits and stochastically fresher information from her than she does from him. Yet among his round trips of equal speed and duration, we prove a counterintuitive reversal: \emph{the trajectory that brings Bob the most bits also brings him the stalest information on average}.
\end{abstract}
\section{Introduction}
In 1905, Einstein set aside a simple way to date distant events: by the arrival of their light at a single clock~\cite[Sec.~1]{einstein1905}. Such dates depend on where that clock sits. He synchronized distant clocks with light signals instead and showed that observers in relative motion disagree on which events are simultaneous~\cite[Sec.~2]{einstein1905}. In 1948, Shannon asked how to reproduce at one point a message selected at another~\cite{shannon1948mathematical}. Timestamp Shannon's message with one of Einstein's clocks. Observers passing the receiver as it arrives agree on every bit, including the timestamp. Yet the ages they assign to the message depend on their motion and can differ by any factor. Information then seems to have a definite content but no definite age. We therefore ask: \emph{how old is information when there is no universal \emph{now}?}

When source and receiver share a time axis, the age of information (AoI) gives the classical answer: the time since the freshest received update was generated~\cite{kaul2012real,sun2017update}. Prior work models clock drift~\cite{salimnejad2025timely} and studies excess age in deep space~\cite{baghaee2026goal}. These ages compare a source timestamp with the receiver's clock, so even perfect clocks leave open what counts as \emph{now} at the source. Franco and Landfeldt~\cite{franco2026relativistic} reconstruct generation times in the receiver's inertial rest frame, but an accelerating receiver keeps switching this frame, so its distant \emph{now} can jump without an update. Radar time~\cite{dolby2001radar} avoids such jumps by timing round-trip signals, but it is still a convention.

\begin{figure}[!t]
\centering
\begin{tikzpicture}[x=0.9cm,y=0.9cm,>={Stealth[length=4.5pt,width=3.5pt]},font=\footnotesize,
  wl/.style={line width=1.2pt,line cap=round},
  ev/.style={circle,inner sep=0pt,minimum size=4.6pt},
  sev/.style={circle,inner sep=0pt,minimum size=3pt},
  ax/.style={fcInk!75,line width=0.7pt}]
\begin{scope}
\draw[ax,->] (-0.6,-0.1) -- (3.5,-0.1) node[yshift=-1.5pt, anchor=north east,fcInk,inner sep=2pt] {space $x^1$};
\draw[ax,->] (-0.6,-0.1) -- (-0.6,4.25) node[fcInk,inner sep=2pt,rotate=90,anchor=south east] {time $x^0$};
\draw[wl,fcInk,->] (0,0.1) -- (0,4.1);
\draw[wl,fcS,->] (1.263,0.100) -- (1.292,0.290) -- (1.327,0.481) -- (1.369,0.671) -- (1.417,0.862) -- (1.470,1.052) -- (1.530,1.243) -- (1.597,1.433) -- (1.669,1.624) -- (1.748,1.814) -- (1.832,2.005) -- (1.923,2.195) -- (2.020,2.386) -- (2.123,2.576) -- (2.233,2.767) -- (2.348,2.957) -- (2.470,3.148) -- (2.598,3.338) -- (2.732,3.529) -- (2.872,3.719) -- (3.018,3.910) -- (3.171,4.100);
\foreach \y in {0.5,0.9,...,3.75} \draw[fcInk,line width=0.6pt] (-0.075,\y) -- (0.075,\y);
\draw[fcS,line width=0.6pt] (1.259,0.521) -- (1.406,0.491);
\draw[fcS,line width=0.6pt] (1.360,0.938) -- (1.504,0.898);
\draw[fcS,line width=0.6pt] (1.492,1.364) -- (1.634,1.315);
\draw[fcS,line width=0.6pt] (1.661,1.802) -- (1.799,1.744);
\draw[fcS,line width=0.6pt] (1.870,2.257) -- (2.004,2.190);
\draw[fcS,line width=0.6pt] (2.128,2.736) -- (2.258,2.661);
\draw[fcS,line width=0.6pt] (2.448,3.251) -- (2.573,3.168);
\draw[fcS,line width=0.6pt] (2.860,3.828) -- (2.980,3.737);
\node[fcInk,above,inner sep=1.5pt] at (0,4.1) {$R$};
\node[fcS,above,inner sep=1.5pt] at (3.171,4.100) {$S$};
\coordinate (r) at (0,2.3);
\begin{scope}\clip (-0.55,0.3) rectangle (3.4,4.2);
\fill[fcL,opacity=0.13] (r) -- ++(-1.0,-1.0) -- ++(2.0,0) -- cycle;
\fill[fcS,opacity=0.10] (r) -- ++(-1.0,1.0) -- ++(2.0,0) -- cycle;
\end{scope}
\draw[fcO,line width=0.8pt,->] (-0.357,1.45) node[below,fcO,inner sep=1.5pt,font=\scriptsize] {$O_+$} -- (0.42,3.3);
\draw[fcG,line width=0.8pt,->] (0.357,1.45) node[below,fcG,inner sep=1.5pt,font=\scriptsize] {$O_-$} -- (-0.357,3.15);
\draw[fcL,dashed,line width=0.6pt] (r) -- (-0.55,1.75);
\draw[fcS!75,dashed,line width=0.6pt] (r) -- (0.95,3.25);
\draw[fcS!75,dashed,line width=0.6pt] (r) -- (-0.55,2.85);
\draw[fcO,line width=0.6pt] (r) ++(67.22:0.92) arc (67.22:45:0.92);
\draw[fcO,line width=0.6pt] (r) ++(45:0.92) arc (45:22.78:0.92);
\node[fcO,font=\scriptsize,inner sep=0pt] at ($(r)+(56.11:1.08)$) {$\theta$};
\node[fcO,font=\scriptsize,inner sep=0pt] at ($(r)+(33.89:1.08)$) {$\theta$};
\draw[fcO,densely dotted,line width=0.8pt] (r) -- (2.900,3.518);
\node[sev,draw=fcS,fill=white,line width=0.8pt] at (2.650,3.413) {};
\node[fcO,anchor=west,font=\scriptsize\itshape,inner sep=1pt] at (2.930,3.518) {$O_+$};
\draw[fcInk,densely dotted,line width=0.8pt] (r) -- (2.226,2.300);
\node[sev,draw=fcS,fill=white,line width=0.8pt] at (1.976,2.300) {};
\node[fcInk,anchor=west,font=\scriptsize\itshape,inner sep=1pt] at (2.256,2.300) {$R$};
\node[sev,draw=fcS,fill=white,line width=0.8pt] at (2.00,0.41) {};
\node[fcInk,font=\tiny,anchor=west,inner sep=1pt] at (2.17,0.41) {observers' \emph{now}};
\fill[fcS,opacity=0.18] (2.00,0.87) -- ++(-0.12,0.12) -- ++(0.24,0) -- cycle;
\draw[fcS!75,line width=0.6pt] (1.88,0.99) -- (2.00,0.87) -- (2.12,0.99);
\node[fcS,font=\tiny,anchor=west,inner sep=1pt] at (2.17,0.93) {future light cone};
\fill[fcL,opacity=0.22] (2.00,0.74) -- ++(-0.12,-0.12) -- ++(0.24,0) -- cycle;
\draw[fcL,line width=0.6pt] (1.88,0.62) -- (2.00,0.74) -- (2.12,0.62);
\node[fcL!80!black,font=\tiny,anchor=west,inner sep=1pt] at (2.17,0.67) {past light cone};
\draw[fcG,densely dotted,line width=0.8pt] (r) -- (1.911,1.498);
\node[sev,draw=fcS,fill=white,line width=0.8pt] at (1.661,1.603) {};
\node[fcG,anchor=west,font=\scriptsize\itshape,inner sep=1pt] at (1.941,1.498) {$O_-$};
\draw[fcInk!40,line width=0.4pt] (-0.6,0.878) -- (1.422,0.878) (-0.6,2.3) -- (r);
\draw[ax] (-0.67,0.878) -- (-0.53,0.878) (-0.67,2.3) -- (-0.53,2.3);
\node[fcInk,font=\scriptsize,anchor=north east,inner sep=1pt] at (-0.66,0.86) {$x_1^0$};
\node[fcInk,font=\scriptsize,anchor=south east,inner sep=1pt] at (-0.66,2.32) {$x_2^0$};
\draw[decorate,decoration={brace,amplitude=4pt},line width=0.7pt,fcA] (-0.70,0.93) -- (-0.70,2.25) node[midway,xshift=-5.5pt,rotate=90,anchor=south,inner sep=0pt] {$\mathrm{AoI}_R$};
\draw[fcA,line width=0.9pt,->] (1.422,0.878) -- ($(r)+(0.08,-0.08)$);
\node[ev,fill=fcS] at (1.422,0.878) {};
\node[fcS,font=\scriptsize,anchor=north west,inner sep=1pt] at (1.46,0.86) {$e_1$};
\node[fcA,font=\tiny,rotate=-45,anchor=south] at (0.88,1.42) {light signal};
\node[ev,fill=fcInk] at (r) {};
\node[fcInk,font=\scriptsize,anchor=south east,inner sep=1pt] at (-0.16,2.30) {$e_2$};
\node[anchor=south,font=\small] at (1.45,4.55) {(a) Coordinate age};
\end{scope}
\begin{scope}[xshift=5.05cm]
\draw[ax,->] (-1.68,-0.1) -- (2.85,-0.1) node[yshift=-1.5pt, anchor=north east,fcInk,inner sep=2pt] {space $x^1$};
\draw[ax,->] (-1.68,-0.1) -- (-1.68,4.25) node[fcInk,inner sep=2pt,rotate=90,anchor=south east] {time $x^0$};
\coordinate (r) at (0,3.6); \coordinate (F) at (1.216,2.384);
\coordinate (L) at (0.647,1.050); \coordinate (rL) at (0,1.6972);
\fill[fcL,opacity=0.13] (r) -- (1.216,2.384) -- (1.164,2.282) -- (1.114,2.179) -- (1.066,2.076) -- (1.018,1.974) -- (0.972,1.871) -- (0.927,1.768) -- (0.883,1.666) -- (0.841,1.563) -- (0.799,1.461) -- (0.759,1.358) -- (0.721,1.255) -- (0.683,1.153) -- (0.647,1.050) -- (rL) -- cycle;
\fill[fcS,opacity=0.10] (1.887,3.550) -- (1.487,3.950) -- (2.287,3.950) -- cycle;
\draw[fcS!75,densely dashed,line width=0.6pt] (1.887,3.550) -- (1.487,3.950) (1.887,3.550) -- (2.287,3.950);
\draw[wl,fcInk,->] (0,0.1) -- (0,4.1);
\draw[wl,fcS,->] (0.373,0.100) -- (0.418,0.288) -- (0.468,0.476) -- (0.523,0.664) -- (0.581,0.852) -- (0.644,1.040) -- (0.711,1.229) -- (0.782,1.417) -- (0.858,1.605) -- (0.937,1.793) -- (1.021,1.981) -- (1.109,2.169) -- (1.202,2.357) -- (1.299,2.545) -- (1.400,2.733) -- (1.505,2.921) -- (1.614,3.110) -- (1.728,3.298) -- (1.846,3.486) -- (1.968,3.674) -- (2.094,3.862) -- (2.225,4.050);
\foreach \y in {0.5,0.9,...,3.75} \draw[fcInk,line width=0.6pt] (-0.075,\y) -- (0.075,\y);
\node[fcInk,above,inner sep=1.5pt] at (0,4.1) {$R$};
\node[fcS,above,inner sep=1.5pt] at (2.225,4.050) {$S$};
\coordinate (Sm) at (0.439,0.367); \coordinate (Vm) at (0,0.806);
\coordinate (Sp) at (0.921,1.756); \coordinate (Dp) at (0,2.677);
\draw[fcMid,densely dashed,line width=0.6pt] (Sm) -- (Vm);
\draw[fcL,dashed,line width=0.9pt] (r) -- (F);
\draw[fcS,line width=0.6pt] (0.407,0.535) -- (0.551,0.493);
\draw[fcS,line width=0.6pt] (0.537,0.958) -- (0.680,0.911);
\draw[fcS,line width=0.6pt] (0.691,1.389) -- (0.832,1.336);
\draw[fcS,line width=0.6pt] (0.872,1.832) -- (1.009,1.770);
\draw[fcS,line width=0.6pt] (1.083,2.286) -- (1.218,2.220);
\draw[fcS,line width=0.6pt] (1.327,2.756) -- (1.460,2.685);
\draw[fcS,line width=0.6pt] (1.610,3.249) -- (1.739,3.171);
\draw[fcS,line width=0.6pt] (1.942,3.770) -- (2.067,3.687);
\draw[fcA,line width=0.9pt,->,shorten >=2.6pt] (L) -- (rL) node[midway,sloped,above=-1.5pt,font=\tiny] {first bit};
\draw[fcA,line width=0.9pt,->,shorten >=2.6pt] (Sp) -- (Dp) node[midway,sloped,above=-1.5pt,font=\tiny] {last bit};
\coordinate (Fb) at ($(F)+(0.36,0)$); \coordinate (Lb) at ($(L)+(0.36,0)$);
\draw[fcInk!45,line width=0.4pt] (F) -- (Fb) (L) -- (Lb) (r) -- (-0.60,3.6) (rL) -- (-0.60,1.6972);
\node[ev,fill=fcInk] at (r) {};
\node[ev,fill=fcS] at (F) {};
\node[ev,fill=fcS] at (L) {};
\node[ev,fill=fcInk] at (rL) {};
\node[ev,fill=fcInk] at (Dp) {};
\node[sev,fill=fcS] at (Sm) {};
\node[sev,fill=fcInk] at (Vm) {};
\node[fcInk,anchor=east,inner sep=1pt,fill=white] at ($(r)+(-0.12,0)$) {$t$};
\node[fcS,anchor=west,inner sep=1pt] at ($(Fb)+(0.05,0.03)$) {$F(t)$};
\node[fcS,anchor=west,inner sep=1pt] at ($(Lb)+(0.12,-0.05)$) {$\sigma_i=L(t)$};
\node[fcS,anchor=west,inner sep=1pt] at ($(Sm)+(0.10,0)$) {$\sigma_{i-1}$};
\node[fcInk,anchor=east,inner sep=1pt] at ($(Dp)+(-0.12,0)$) {$D_i$};
\node[fcInk,anchor=east,inner sep=1pt] at ($(Vm)+(-0.10,0)$) {$V_{i-1}$};
\node[fcInk,anchor=east,inner sep=1pt,fill=white] at ($(rL)+(-0.12,0)$) {$V_i$};
\draw[decorate,decoration={brace,amplitude=4pt,aspect=0.74},line width=0.7pt,fcA] (-0.60,1.6972) -- (-0.60,3.6);
\node[fcA,anchor=east,inner sep=1pt] at (-0.79,3.105) {$A(t)$};
\draw[decorate,decoration={brace,amplitude=4pt,mirror},line width=0.7pt,fcS]
  (Lb) -- (Fb)
  node[midway,anchor=west,xshift=5pt,yshift=-2pt] {$\Delta_S(t)$};
\node[anchor=south,font=\small] at (0.9,4.55) {(b) Causal age};
\end{scope}
\end{tikzpicture}
\caption{Coordinate age and causal age. (a) The receiver $R$ and two observers $O_\pm$ meet at $e_2=z_R(t)$ and receive the light signal emitted at $e_1$, but their lines of simultaneity (dotted) pick different source events. The bracket marks the coordinate age in $R$'s rest frame. (b) Under zero waiting, the first and last bits of update~$i$ arrive at $V_i$ and $D_i$. The causal age $A(t)$ and the source-clock deficit $\Delta_S(t)=F(t)-L(t)$ are the two sides of the shaded region, read on the clocks of $R$ and $S$.}
\label{fig:spacetime}
\end{figure}
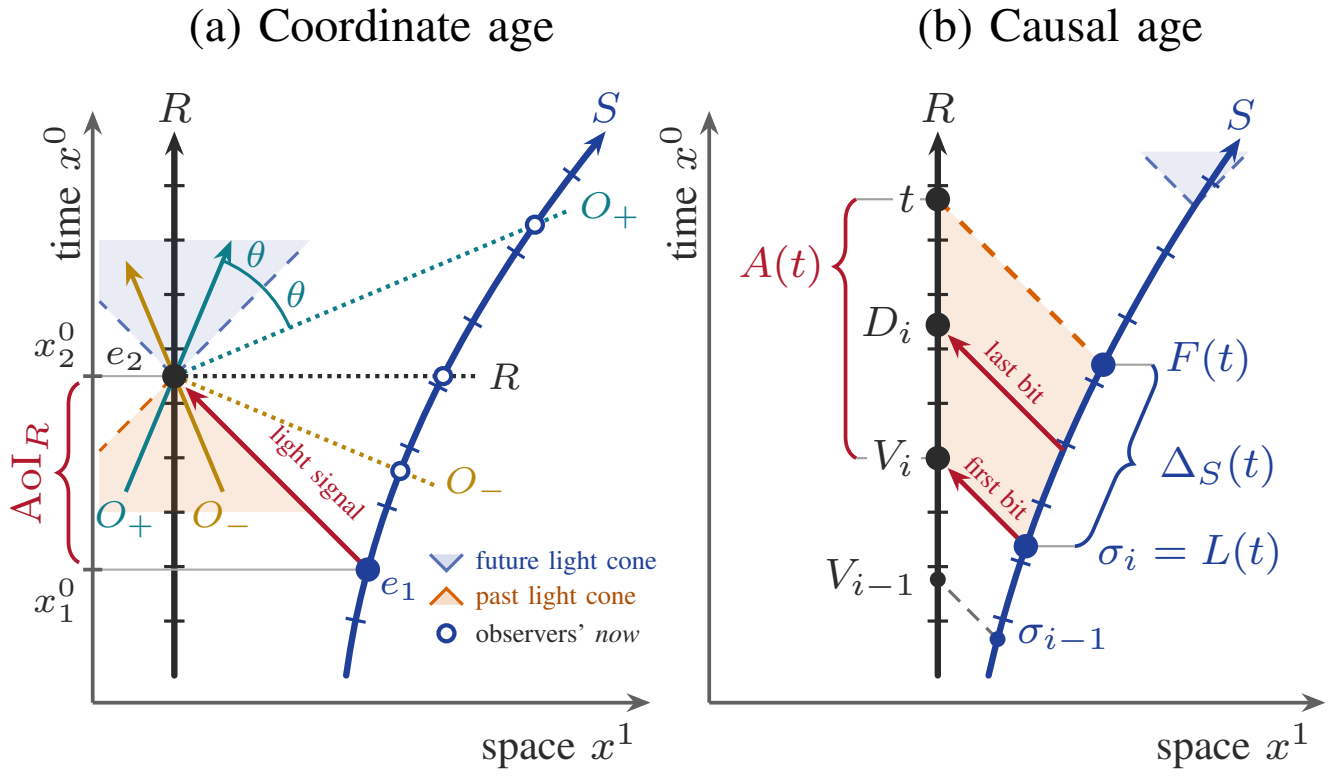

We return to the single clock that Einstein set aside, which needs no convention of simultaneity. Its dates depend on where it sits, but freshness matters only at the receiver, so we place it there. As in one-way timing~\cite{messerschmitt2023timing}, we date each source event by when its light could first arrive. Light has the same speed for every observer, so at each receiver instant, all observers agree on the latest source event that could have influenced the receiver. Its timestamp, the \emph{causal frontier}, is what a telescope would show on the source clock (Fig.~\ref{fig:spacetime}(b)).

The frontier advances continuously. A stream of updates follows it in steps. We define the \emph{causal age} as the \emph{proper time} elapsed on the receiver's own clock since the frontier reached the freshest decoded timestamp, and prove that three axioms single it out. This age belongs to the receiver, not to a frame: all observers agree on its value. We also show that, under any fixed synchronization convention, the classical AoI is the causal age plus a convention-dependent offset, as in the receiver's inertial rest frame~\cite{franco2026relativistic}. Mapping each update to its first possible arrival yields a single-server queue on this clock, without synchronizing the terminals (Section~II).

For a Gaussian channel without path loss, Jarett and Cover~\cite{jarett1981asymmetries} asked how many bits reach a moving receiver. We ask how fresh they are. At fixed power and bandwidth, the Doppler factor sets both the pace of the frontier and the bit rate. Waiting can pay off when service times are highly random~\cite{sun2017update}, and a policy with foresight might wait for a higher rate. We prove that any gain vanishes: under slowly varying rates bounded away from zero, zero-wait updating asymptotically minimizes the mean causal age and, more strongly, the fraction of receiver time above every age threshold, even against policies with foresight and preemption (Section~III). The arithmetic mean of the rate sets the bits received~\cite{jarett1981asymmetries}; we show that \emph{its harmonic mean sets the optimal mean age}.

In the twin paradox~\cite{taylor1992spacetime}, the traveler, Bob, ages less than his twin, Alice. Kova\v{c}evi\'{c} et al.~\cite{kovacevic2024twin} showed that, at constant speed and equal, sufficiently high power, more bits per unit of sender time can flow to him than from him. We prove that \emph{his information also ages less}: on nontrivial closed journeys, he receives stochastically larger Doppler factors than Alice, so his optimal causal age is stochastically smaller on long trips (Section~IV). Between the twins, a higher rate thus means fresher information, as intuition suggests.

We prove a counterintuitive \mbox{reversal} among Bob's possible trajectories at fixed speed: \emph{the highest average rate comes with the stalest \mbox{information}}. On long trips, the radial round trip maximizes both rate and optimal mean age, whereas many laps around Alice approach both infima (Fig.~\ref{fig:routes}(d)). As the speed approaches that of light at fixed signal-to-noise ratio (SNR), their rate ratio tends to one while their age ratio diverges.

\section{System Model}\label{sec:model}

We consider a source $S$, such as a spacecraft, that sends $b$-bit status updates to a receiver $R$, such as a ground station or another spacecraft, while both move slower than light and each keeps its own clock. Since no common time axis is privileged, we build the model on the causal relations among spacetime events. Geometry fixes when a source event could first influence $R$ (Sections~\ref{sec:model}-A--\ref{sec:model}-D), whereas an update's decoding time also depends on the link and the policy (Section~\ref{sec:model}-E).

\subsection{Worldlines and Light Cones}

An event, such as the emission of a bit by $S$, is a place at an instant, i.e., a point of the $(1+n)$-dimensional Minkowski spacetime $\mathbb M$~\cite{taylor1992spacetime}, with one time and $n$ space dimensions ($n=1$ in Fig.~\ref{fig:spacetime}). In any inertial reference frame, we write $e=(x^0,\mathbf x)$ with time coordinate $x^0\in\mathbb R$ and position $\mathbf x=(x^1,\dots,x^n)\in\mathbb R^n$. Clocks at rest in the frame, synchronized by light signals, read the \emph{coordinate time} $x^0/c$, where $c$ is the speed of light. Each terminal traces a \emph{worldline}, the curve of events it occupies, parametrized by its own clock reading, i.e., its \emph{proper time}. We write $z_S,z_R:\mathbb R\to\mathbb M$, where $z_S(\sigma)$ and $z_R(t)$ are the events at which the respective clocks read $\sigma$ and $t$. In Fig.~\ref{fig:spacetime}, $x^0$ increases upward, and ticks mark equal steps of each clock. Both terminals move forward in time and slower than light, so their worldlines are \emph{future-directed} and \emph{timelike}; we also take them locally absolutely continuous.

Let $e_k=(x_k^0,\mathbf x_k)$ denote indexed events. A light flash at $e_1$ reaches exactly the events $e_2$ with $x_2^0-x_1^0=\|\mathbf x_2-\mathbf x_1\|$. These events form the \emph{future light cone} of $e_1$, and $e_1$ lies on the \emph{past light cone} of each of them (e.g., $e_2=z_R(t)$ in Fig.~\ref{fig:spacetime}(a)). We write $e_1\preceq e_2$ if $e_2$ lies on or inside the future light cone of $e_1$, i.e., $x_2^0-x_1^0\ge\|\mathbf x_2-\mathbf x_1\|$. We call $\preceq$ the \emph{causal order}~\cite{zeeman1964causality}: it tells whether $e_1$ can influence $e_2$ through a signal no faster than light. Since every inertial observer measures the same speed of light, all observers agree on which events light can link, and hence on the light cones and the causal order.

\subsection{Coordinate Age and the Distant ``Now''}

Fix an inertial reference frame, such as $R$'s rest frame in Fig.~\ref{fig:spacetime}(a), and let the freshest update be generated at $e_1=(x_1^0,\mathbf x_1)$ and received at $e_2=(x_2^0,\mathbf x_2)=z_R(t)$, so $e_1\preceq e_2$. Its classical AoI on reception is the \emph{coordinate age} $(x_2^0-x_1^0)/c$, marked by the bracket on the time axis. This age, however, changes with the frame. In Fig.~\ref{fig:spacetime}(a), a light signal emitted by $S$ at $e_1$ travels a distance $\ell\triangleq\|\mathbf x_2-\mathbf x_1\|$ to $e_2$, where $R$ and two inertial observers meet and receive it. Observer $O_+$ moves toward the emission point and $O_-$ away from it, both at speed $\beta c$, $0<\beta<1$, along the line of propagation. Each dotted \emph{line of simultaneity} connects the events simultaneous with $e_2$ in one observer's rest frame, and the light cone makes equal angles $\theta$ with this line and the observer's worldline. Each line meets $z_S$ at a different event, one distant \emph{now} for each observer~\cite{taylor1992spacetime}. For the same events $e_1$ and $e_2$, the Lorentz transformation gives the three observers different AoIs:
\begin{itemize}
\item the receiver $R$: $\mathrm{AoI}_R=\ell/c$;
\item the observer $O_+$: $\mathrm{AoI}_{O_+}=\sqrt{(1+\beta)/(1-\beta)}\,\mathrm{AoI}_R$;
\item the observer $O_-$: $\mathrm{AoI}_{O_-}=\sqrt{(1-\beta)/(1+\beta)}\,\mathrm{AoI}_R$.
\end{itemize} At $\beta=0.8$, a signal one hour old for $R$ is three hours old for $O_+$ and twenty minutes old for $O_-$. As $\beta$ ranges over $(0,1)$, these three ages cover $(0,\infty)$. \emph{The distant \emph{now} thus belongs to the observer, not to the events.} Herein lies the difficulty: the coordinate age of $R$'s information changes with the frame in which $R$ is described, no inertial frame is privileged, and an accelerating $R$ has no single frame of its own.

\subsection{Causal Frontier}
Causality resolves this difficulty: observers disagree on which source event happens \emph{now}, but, as $\preceq$ is frame-independent, all agree on which source events \emph{could have influenced} $z_R(t)$, namely those on or inside its past light cone.

The causal future and past of an event $e$ are $J^+(e)\triangleq\{e':e\preceq e'\}$ and $J^-(e)\triangleq\{e':e'\preceq e\}$, the events on or inside its future and past light cones~\cite{wald1984general} (blue and orange in Fig.~\ref{fig:spacetime}(a)).  We assume that $S$ is already visible to $R$ at $t=0$. At receiver proper time $t{}\ge0$, the \emph{causal frontier}
\begin{equation}\label{eq:frontier}
F(t)\triangleq\sup\{\sigma: z_S(\sigma)\in J^-(z_R(t))\}
\end{equation}
is the latest source proper time that could have causally influenced $R$. In Fig.~\ref{fig:spacetime}(b), the past light cone of $z_R(t)$ meets the source worldline at $z_S(F(t))$, and this event replaces the distant \emph{now}. The frontier is determined by the two worldlines alone, whether or not any signal is sent, and is the relativistic counterpart of the retarded time in electrodynamics~\cite{jackson1999classical}. \emph{Through a telescope, $R$ would see $S$'s clock read $F(t)$.}

The rate at which this clock appears to run defines the \emph{Doppler factor} $g(t)\triangleq F'(t)$~\cite{bondi1964relativity,helfer2013light}. A carrier emitted at frequency $f>0$ is received at frequency $g(t)f$.

The \emph{first-arrival time} of an event $e\in\mathbb M$,
\begin{equation}\label{eq:arrival}
V_R(e)\triangleq\inf\{t\in\mathbb R: z_R(t)\in J^+(e)\},
\end{equation}
is the earliest receiver time at which $e$ can influence $R$.

Lemma~\ref{lem:frontier} shows that $F$ and $V_R$ invert each other.
\begin{lemma}[Causal frontier]\label{lem:frontier}
The following assertions hold:
\begin{itemize}
\item[(i)] $F$ is continuous and strictly increasing, hence invertible.
\item[(ii)] Its rate $g$ is positive a.e.
\item[(iii)] Its inverse gives first arrivals: $V_R(z_S(\sigma))=F^{-1}(\sigma)$ for every $\sigma$ in the range of $F$.
\end{itemize}
\end{lemma}
\begin{proof}
See Appendix~\ref{app:frontier} for the proof.
\end{proof}

\subsection{Causal Age}

We let an update start to age at its first possible arrival. Consider a generation event $e=z_S(\sigma)$. Through the telescope, $R$ first sees $S$'s clock read $\sigma$ at $V_R(e)$, whereas decoding may come much later. We write $A(t,e)\ge0$ for the age of $e$ at receiver proper time $t\ge V_R(e)$.

The source generates status updates, indexed by $i=0,1,\dots$ in order of generation. Update $i$ is generated at source proper time $\sigma_i$, and $R$ decodes it at receiver proper time $D_i$, if at all. At $t=0$, $R$ already holds update~$0$, generated at $\sigma_0=F(0)$. The freshest timestamp at $R$ is
\begin{equation}\label{eq:freshest}
L(t)\triangleq\max\{\sigma_i: D_i\le t\},
\end{equation}
and the age of $R$'s information is $A(t)=A\big(t,z_S(L(t))\big)$. Three axioms, on which all observers agree, govern $A(t,e)$:
\begin{itemize}
\item \emph{Causal state:} $A(t,e)$ depends only on $e$, $z_R(t)$, the receiver's worldline and clock, and the causal order. It does not depend on coordinates or on when and along which path the update was delivered.
\item \emph{Causal zero:} $A(V_R(e),e)=0$.
\item \emph{Local clock:} $A(t,e)$ advances with $R$'s proper time: $A(t_2,e)-A(t_1,e)=t_2-t_1$ for $V_R(e)\le t_1\le t_2$.
\end{itemize}
\begin{lemma}[Causal age]\label{thm:unique}
The unique age satisfying these axioms is $A(t,e)=t-V_R(e)$. The \emph{causal age} at $R$ is
\begin{equation}\label{eq:age}
A(t)=t-F^{-1}\big(L(t)\big).
\end{equation}
\end{lemma}
\begin{proof}
Fix $e$. The causal-zero and local-clock axioms give $A(t,e)=A\big(V_R(e),e\big)+t-V_R(e)=t-V_R(e)$. Conversely, $t-V_R(e)$ depends only on $e$, $R$'s worldline and clock, and the causal order through~\eqref{eq:arrival}, so it satisfies all three axioms. Lemma~\ref{lem:frontier} then gives~\eqref{eq:age}.
\end{proof}

We call $A(t)$ the \emph{causal age}: it is the receiver's proper time since the freshest decoded update first became causally reachable. Both ends of this duration lie on $R$'s worldline, so all observers agree on its value. Two receivers that meet may still hold different causal ages for the same update, since each reads its own clock. The axioms exclude the natural alternatives. The coordinate age depends on the frame and is positive at first arrival, and the time since decoding depends on when the update was delivered. The source-clock deficit $\Delta_S(t)\triangleq F(t)-L(t)$ is also invariant, but it grows at rate $g(t)$ between deliveries, so it fails the local-clock axiom. The spacetime interval between $z_S(L(t))$ and $z_R(t)$ is invariant and vanishes at first arrival, but for terminals at rest at distance $\ell$ it equals $\sqrt{A(t)^2+2A(t)\ell/c}$, which fails the same axiom.

In classical AoI, an update instead ages from its generation instant. For a distant source, this requires a \emph{synchronization convention}, a rule that declares which reading $\Theta_R(e)$ of $R$'s clock is simultaneous with each source event $e$. Examples are the rest-frame time of an inertial receiver and radar time~\cite{dolby2001radar}. Since $t-\Theta_R(e)=A(t,e)+[V_R(e)-\Theta_R(e)]$, the classical AoI of an update under any fixed convention is its causal age plus an offset fixed by $e$ and the convention. In an inertial receiver's rest frame, this offset is the light-travel time, and the classical AoI is the age that~\cite{franco2026relativistic} reconstructs. A turn of $R$ can shift its distant \emph{now}, but not a recorded first arrival.

\subsection{Doppler Channel and Update Policies}

We adopt the channel of Jarett and Cover~\cite{jarett1981asymmetries}, a Gaussian link without path loss. At rest, it has bandwidth $B$ and SNR~$s$. At Doppler factor $g$, the receiver sees bandwidth $gB$ and SNR $gs$, so this link, modeled as a reliable bit pipe, carries
\begin{equation}\label{eq:rate}
C_R(g)\triangleq gB\log_2(1+gs)
\end{equation}
bits per unit of receiver time~\cite{jarett1981asymmetries}. The factor $g$ thus plays two roles: it sets the rate of this channel and the rate at which the causal frontier advances (Lemma~\ref{lem:frontier}).

Each update describes the source state at its generation time, and the receiver decodes it once all its $b$ bits have arrived. An \emph{update policy} may know both worldlines, and hence all future rates. It decides whether to generate an update and which update to transmit, so it may wait~\cite{sun2017update,atasayar2025fresh}, queue~\cite{kaul2012real}, discard~\cite{costa2016age}, preempt~\cite{kaul2012status,li2026taming}, and interleave. A bit emitted at source time $\sigma$ reaches $R$ along a light ray at receiver time $V_R(z_S(\sigma))$. Update $i$ thus has the virtual generation time $V_i\triangleq V_R(z_S(\sigma_i))$ on the receiver's clock, and its service at rate $r(t){}\triangleq C_R(g(t))$ starts no earlier; hence $D_i\ge V_i$. Thus three instants describe update~$i$: $\sigma_i$ on the source clock, and $V_i$ and $D_i$ on the receiver clock.

The map $F^{-1}$ is increasing and takes each decoded $\sigma_i$ to $V_i$ (Lemma~\ref{lem:frontier}), so~\eqref{eq:age} becomes, under every policy,
\begin{equation}\label{eq:queue}
A(t)=t-\max\{V_i: D_i\le t\}.
\end{equation}
This is the AoI of a single-server queue on the receiver's clock: update $i$ arrives at $V_i$, is served at rate $r(t)$, and departs at $D_i$. The propagation delay is absorbed into $V_i$, so
the motion enters only through $V_i$ and the service rate $r(t)$. On a window $[0,H]$, we seek policies that minimize the average age $\frac1H\int_0^HA(t)\,dt$ and, more strongly, the fraction $\frac1H\int_0^H\mathbf 1\{A(t)>z\}\,dt$ for every threshold $z\ge0$. Under \emph{zero-wait updating}, the source generates each update once the previous one has been sent and transmits it without interruption. The last bit of update~$i$ and the generation of update~$i+1$ share a source event. Its light ray reaches $R$ at $D_i$, so $V_{i+1}=D_i$, with no acknowledgment. Zero-wait updating sends each update upon generation, so its first bit arrives at $V_i$ (Fig.~\ref{fig:spacetime}(b)), and $R$ reads the causal age on its own clock, with neither $S$'s worldline nor a timestamp.

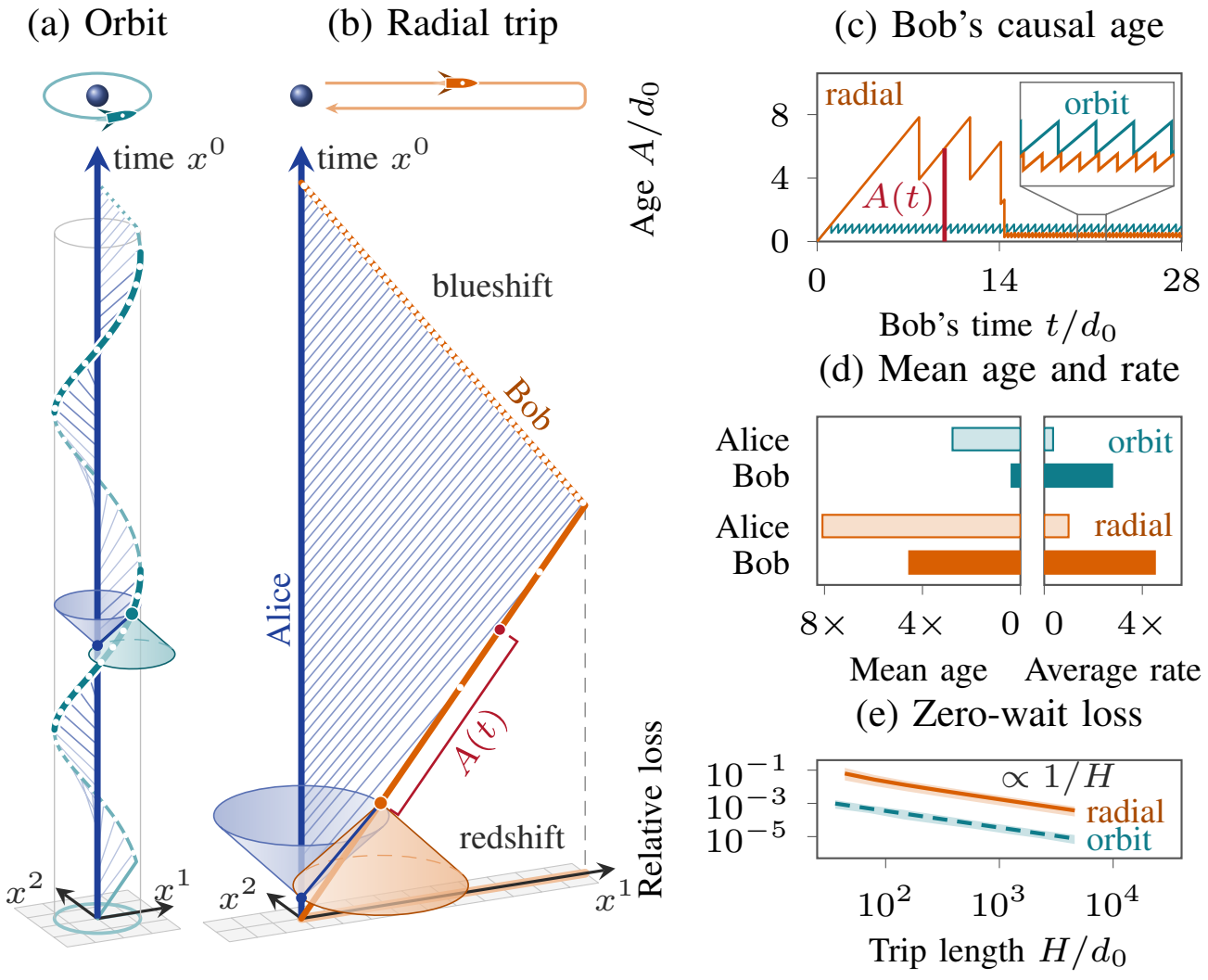
\begin{figure}[t]
\centering
\begin{tikzpicture}[font=\footnotesize]
\pgfplotsset{panel/.style={scale only axis, width=2.6cm, height=1cm, anchor=south west, tick align=outside, tick pos=left, axis line style={fcInk!80}, tick style={fcInk!80},
  major tick length=2pt, minor tick length=1.2pt, every tick label/.append style={font=\scriptsize}, every axis label/.append style={font=\scriptsize},
  title style={font=\footnotesize, yshift=-4pt}, xlabel style={yshift=3pt}, ylabel style={at={(axis description cs:-0.378,0.5)}, anchor=south}, nodes={font=\scriptsize}, every axis plot/.append style={line join=round}}}
\begin{scope}[yshift=-0.15cm, every node/.style={font=\scriptsize}]
\fill[fcMid!8] (0.449,0.197) -- (1.259,0.326) -- (0.881,0.603) -- (0.071,0.474) -- cycle;
\draw[fcMid!40, line width=0.2pt] (0.449,0.197) -- (0.071,0.474) (0.651,0.229) -- (0.274,0.506) (0.854,0.261) -- (0.476,0.539) (1.056,0.294) -- (0.679,0.571) (1.259,0.326) -- (0.881,0.603) (0.449,0.197) -- (1.259,0.326) (0.354,0.266) -- (1.165,0.395) (0.26,0.335) -- (1.07,0.465) (0.165,0.405) -- (0.976,0.534) (0.071,0.474) -- (0.881,0.603);
\draw[fcO!45, line width=0.7pt] (0.665,0.4) ellipse [x radius=0.307, y radius=0.105] (0.665,0.4) -- (0.943,0.444);
\draw[fcInk, line width=0.6pt, -stealth] (0.665,0.4) -- (1.21,0.487) node[anchor=south, inner sep=1pt, text=fcInk] {$x^1$};
\draw[fcInk, line width=0.6pt, -stealth] (0.665,0.4) -- (0.365,0.62) node[anchor=east, inner sep=1.5pt, text=fcInk] {$x^2$};
\draw[fcMid!45, line width=0.25pt] (0.358,0.4) -- (0.358,5.29) (0.972,0.4) -- (0.972,5.29) (0.665,5.29) ellipse [x radius=0.307, y radius=0.105];
\draw[fcS!32, line width=0.25pt] (0.665,0.524) -- (0.922,0.869) (0.665,0.625) -- (0.865,0.993) (0.665,0.726) -- (0.793,1.11) (0.665,0.828) -- (0.71,1.22) (0.665,0.929) -- (0.624,1.321) (0.665,1.031) -- (0.541,1.415) (0.665,1.132) -- (0.468,1.501) (0.665,1.233) -- (0.411,1.58) (0.665,1.335) -- (0.373,1.655) (0.665,1.436) -- (0.358,1.728) (0.665,2.652) -- (0.966,2.962) (0.665,2.754) -- (0.937,3.091) (0.665,2.855) -- (0.886,3.216) (0.665,2.957) -- (0.819,3.336) (0.665,3.058) -- (0.739,3.448) (0.665,3.159) -- (0.653,3.552) (0.665,3.261) -- (0.569,3.649) (0.665,3.362) -- (0.492,3.737) (0.665,3.463) -- (0.428,3.818) (0.665,3.565) -- (0.383,3.895) (0.665,3.666) -- (0.361,3.968) (0.665,4.882) -- (0.97,5.182) (0.665,4.984) -- (0.949,5.312) (0.665,5.077) -- (0.911,5.371) (0.665,5.168) -- (0.872,5.415) (0.665,5.259) -- (0.833,5.459) (0.665,5.35) -- (0.794,5.504) (0.665,5.441) -- (0.755,5.548) (0.665,5.531) -- (0.716,5.592) (0.665,5.622) -- (0.677,5.637);
\draw[fcO!60, line width=0.7pt, line cap=round, line join=round] (0.665,0.4) -- (0.943,0.805) -- (0.924,0.864) -- (0.9,0.922) -- (0.872,0.979) -- (0.841,1.035) -- (0.807,1.089) -- (0.77,1.142) -- (0.731,1.193) -- (0.692,1.242) -- (0.652,1.29) -- (0.612,1.336) -- (0.573,1.379) -- (0.535,1.422) -- (0.5,1.462) -- (0.468,1.501) -- (0.439,1.539) -- (0.414,1.575) -- (0.393,1.611) -- (0.377,1.646) -- (0.365,1.68) -- (0.359,1.713) -- (0.358,1.747);
\draw[fcO!60, line width=0.7pt, line cap=round, line join=round] (0.972,2.888) -- (0.967,2.949) -- (0.958,3.009) -- (0.943,3.069) -- (0.924,3.129) -- (0.9,3.187) -- (0.872,3.244) -- (0.841,3.3) -- (0.807,3.354) -- (0.77,3.407) -- (0.731,3.458) -- (0.692,3.507) -- (0.652,3.554) -- (0.612,3.6) -- (0.573,3.644) -- (0.535,3.686) -- (0.5,3.727) -- (0.468,3.766) -- (0.439,3.804) -- (0.414,3.84) -- (0.393,3.875) -- (0.377,3.91) -- (0.365,3.944) -- (0.359,3.978) -- (0.358,4.011);
\draw[fcO!60, line width=0.7pt, line cap=round, line join=round] (0.972,5.153) -- (0.967,5.213) -- (0.958,5.274) -- (0.943,5.334) -- (0.665,5.65);
\path plot[only marks, mark=*, mark size=0.4pt, mark options={white}] coordinates {(0.922,0.869) (0.865,0.993) (0.793,1.11) (0.71,1.22) (0.624,1.321) (0.541,1.415) (0.468,1.501) (0.411,1.58) (0.373,1.655) (0.358,1.728) (0.966,2.962) (0.937,3.091) (0.886,3.216) (0.819,3.336) (0.739,3.448) (0.653,3.552) (0.569,3.649) (0.492,3.737) (0.428,3.818) (0.383,3.895) (0.361,3.968) (0.97,5.182) (0.949,5.312) (0.911,5.371) (0.872,5.415) (0.833,5.459) (0.794,5.504) (0.755,5.548) (0.716,5.592) (0.677,5.637)};
\shade[left color=fcS!42, right color=fcS!8, opacity=0.85] (0.665,2.637) ellipse [x radius=0.307, y radius=0.105];
\draw[fcS!62, line width=0.3pt] (0.665,1.537) -- (0.368,1.8) (0.665,1.639) -- (0.401,1.874) (0.665,1.74) -- (0.454,1.952) (0.665,1.841) -- (0.524,2.037) (0.665,1.943) -- (0.605,2.128) (0.665,2.044) -- (0.691,2.228) (0.665,2.146) -- (0.775,2.336) (0.665,2.247) -- (0.85,2.452) (0.665,2.348) -- (0.911,2.574) (0.665,2.45) -- (0.952,2.701) (0.665,2.551) -- (0.971,2.831) (0.665,3.767) -- (0.362,4.04) (0.665,3.869) -- (0.387,4.113) (0.665,3.97) -- (0.434,4.19) (0.665,4.072) -- (0.499,4.272) (0.665,4.173) -- (0.577,4.361) (0.665,4.274) -- (0.662,4.458) (0.665,4.376) -- (0.747,4.563) (0.665,4.477) -- (0.826,4.676) (0.665,4.578) -- (0.892,4.796) (0.665,4.68) -- (0.941,4.922) (0.665,4.781) -- (0.967,5.051);
\draw[fcS, line width=1.3pt, -stealth] (0.665,0.4) -- (0.665,5.913);
\node[anchor=west, inner sep=3pt, text=fcInk] at (0.665,5.86) {time $x^0$};
\shade[left color=fcS!10, right color=fcS!50, opacity=0.8] (0.665,2.348) -- (0.379,2.598) arc [start angle=201.344, end angle=338.656, x radius=0.307, y radius=0.105] -- cycle;
\draw[fcS!75, line width=0.3pt] (0.665,2.637) ellipse [x radius=0.307, y radius=0.105] (0.379,2.598) -- (0.665,2.348) -- (0.951,2.598);
\draw[preaction={draw=white, line width=2.3pt}, fcO, line width=1.25pt, line cap=round, line join=round] (0.358,1.747) -- (0.363,1.78) -- (0.372,1.814) -- (0.387,1.848) -- (0.406,1.884) -- (0.43,1.92) -- (0.458,1.957) -- (0.489,1.995) -- (0.523,2.036) -- (0.56,2.077) -- (0.599,2.121) -- (0.638,2.166) -- (0.678,2.212) -- (0.718,2.261) -- (0.757,2.312) -- (0.795,2.364) -- (0.83,2.418) -- (0.862,2.473) -- (0.891,2.529) -- (0.916,2.587) -- (0.937,2.646) -- (0.953,2.706) -- (0.965,2.766) -- (0.971,2.827) -- (0.972,2.888);
\draw[preaction={draw=white, line width=2.3pt}, fcO, line width=1.25pt, line cap=round, line join=round] (0.358,4.011) -- (0.363,4.045) -- (0.372,4.079) -- (0.387,4.113) -- (0.406,4.148) -- (0.43,4.184) -- (0.458,4.221) -- (0.489,4.26) -- (0.523,4.3) -- (0.56,4.342) -- (0.599,4.385) -- (0.638,4.43) -- (0.678,4.477) -- (0.718,4.526) -- (0.757,4.576) -- (0.795,4.628) -- (0.83,4.682) -- (0.862,4.737) -- (0.891,4.794) -- (0.916,4.852) -- (0.937,4.911) -- (0.953,4.971) -- (0.965,5.031) -- (0.971,5.092) -- (0.972,5.153);
\shade[left color=fcO!12, right color=fcO!52, opacity=0.7] (0.911,2.574) -- (0.625,2.324) arc [start angle=158.656, end angle=381.344, x radius=0.307, y radius=0.105] -- cycle;
\draw[fcO!80!black, line width=0.3pt] (0.911,2.574) -- (0.625,2.324) arc [start angle=158.656, end angle=381.344, x radius=0.307, y radius=0.105] -- cycle;
\draw[fcO!60, line width=0.25pt, densely dashed] (1.197,2.324) arc [start angle=21.344, end angle=158.656, x radius=0.307, y radius=0.105];
\draw[fcS, line width=0.6pt] (0.665,2.348) -- (0.911,2.574);
\path plot[only marks, mark=*, mark size=0.5pt, mark options={white}] coordinates {(0.368,1.8) (0.401,1.874) (0.454,1.952) (0.524,2.037) (0.605,2.128) (0.691,2.228) (0.775,2.336) (0.85,2.452) (0.911,2.574) (0.952,2.701) (0.971,2.831) (0.362,4.04) (0.387,4.113) (0.434,4.19) (0.499,4.272) (0.577,4.361) (0.662,4.458) (0.747,4.563) (0.826,4.676) (0.892,4.796) (0.941,4.922) (0.967,5.051)};
\fill[fcS] (0.665,2.348) circle [radius=1.1pt];
\filldraw[fill=fcO, draw=white, line width=0.3pt] (0.911,2.574) circle [radius=1.4pt];
\fill[fcMid!8] (1.607,0.234) -- (4.24,0.654) -- (4.051,0.792) -- (1.418,0.372) -- cycle;
\draw[fcMid!40, line width=0.2pt] (1.607,0.234) -- (1.418,0.372) (1.809,0.266) -- (1.62,0.405) (2.012,0.298) -- (1.823,0.437) (2.214,0.331) -- (2.026,0.469) (2.417,0.363) -- (2.228,0.502) (2.62,0.395) -- (2.431,0.534) (2.822,0.428) -- (2.633,0.566) (3.025,0.46) -- (2.836,0.598) (3.227,0.492) -- (3.038,0.631) (3.43,0.525) -- (3.241,0.663) (3.632,0.557) -- (3.443,0.695) (3.835,0.589) -- (3.646,0.728) (4.037,0.621) -- (3.848,0.76) (4.24,0.654) -- (4.051,0.792) (1.607,0.234) -- (4.24,0.654) (1.512,0.303) -- (4.145,0.723) (1.418,0.372) -- (4.051,0.792);
\draw[fcL!40, line width=1.8pt, line cap=round] (2.12,0.4) -- (4.145,0.723);
\draw[fcInk, line width=0.6pt, -stealth] (2.12,0.4) -- (4.36,0.757) node[anchor=north, inner sep=2pt, text=fcInk] {$x^1$};
\draw[fcInk, line width=0.6pt, -stealth] (2.12,0.4) -- (1.87,0.583) node[anchor=east, inner sep=1pt, text=fcInk] {$x^2$};
\draw[fcMid!75, line width=0.3pt, densely dashed] (4.145,3.348) -- (4.145,0.723);
\shade[left color=fcS!42, right color=fcS!8, opacity=0.85] (2.12,1.134) ellipse [x radius=0.625, y radius=0.214];
\draw[fcS!55, line width=0.3pt] (2.12,0.547) -- (2.686,1.224) (2.12,0.694) -- (3.253,2.049) (2.12,0.84) -- (3.819,2.873) (2.12,0.964) -- (4.129,3.367) (2.12,1.055) -- (4.09,3.411) (2.12,1.146) -- (4.051,3.455) (2.12,1.237) -- (4.012,3.5) (2.12,1.328) -- (3.973,3.544) (2.12,1.418) -- (3.934,3.588) (2.12,1.509) -- (3.895,3.633) (2.12,1.6) -- (3.856,3.677) (2.12,1.691) -- (3.817,3.721) (2.12,1.782) -- (3.778,3.766) (2.12,1.873) -- (3.739,3.81) (2.12,1.964) -- (3.7,3.854) (2.12,2.055) -- (3.661,3.899) (2.12,2.146) -- (3.622,3.943) (2.12,2.237) -- (3.583,3.987) (2.12,2.328) -- (3.544,4.032) (2.12,2.419) -- (3.505,4.076) (2.12,2.51) -- (3.466,4.12) (2.12,2.601) -- (3.427,4.165) (2.12,2.692) -- (3.388,4.209) (2.12,2.783) -- (3.349,4.253) (2.12,2.874) -- (3.31,4.298) (2.12,2.965) -- (3.271,4.342) (2.12,3.056) -- (3.232,4.386) (2.12,3.147) -- (3.193,4.431) (2.12,3.238) -- (3.154,4.475) (2.12,3.329) -- (3.115,4.519) (2.12,3.42) -- (3.076,4.564) (2.12,3.511) -- (3.037,4.608) (2.12,3.602) -- (2.998,4.652) (2.12,3.693) -- (2.959,4.696) (2.12,3.784) -- (2.92,4.741) (2.12,3.875) -- (2.881,4.785) (2.12,3.966) -- (2.842,4.829) (2.12,4.057) -- (2.803,4.874) (2.12,4.148) -- (2.764,4.918) (2.12,4.239) -- (2.725,4.962) (2.12,4.33) -- (2.686,5.007) (2.12,4.421) -- (2.647,5.051) (2.12,4.512) -- (2.608,5.095) (2.12,4.603) -- (2.569,5.14) (2.12,4.694) -- (2.53,5.184) (2.12,4.785) -- (2.491,5.228) (2.12,4.876) -- (2.452,5.273) (2.12,4.966) -- (2.413,5.317) (2.12,5.057) -- (2.374,5.361) (2.12,5.148) -- (2.335,5.406) (2.12,5.239) -- (2.296,5.45) (2.12,5.33) -- (2.257,5.494) (2.12,5.421) -- (2.218,5.539) (2.12,5.512) -- (2.179,5.583) (2.12,5.603) -- (2.14,5.627);
\draw[fcS, line width=1.3pt, -stealth] (2.12,0.4) -- (2.12,5.913);
\node[anchor=west, inner sep=3pt, text=fcInk] at (2.12,5.86) {time $x^0$};
\shade[left color=fcS!10, right color=fcS!50, opacity=0.8] (2.12,0.547) -- (1.538,1.056) arc [start angle=201.344, end angle=338.656, x radius=0.625, y radius=0.214] -- cycle;
\draw[fcS!75, line width=0.3pt] (2.12,1.134) ellipse [x radius=0.625, y radius=0.214] (1.538,1.056) -- (2.12,0.547) -- (2.702,1.056);
\draw[fcL, line width=1.25pt, line cap=round, line join=round] (2.12,0.4) -- (4.145,3.348) -- (2.12,5.65);
\shade[left color=fcL!12, right color=fcL!52, opacity=0.7] (2.686,1.224) -- (2.104,0.715) arc [start angle=158.656, end angle=381.344, x radius=0.625, y radius=0.214] -- cycle;
\draw[fcL!80!black, line width=0.3pt] (2.686,1.224) -- (2.104,0.715) arc [start angle=158.656, end angle=381.344, x radius=0.625, y radius=0.214] -- cycle;
\draw[fcL!60, line width=0.25pt, densely dashed] (3.269,0.715) arc [start angle=21.344, end angle=158.656, x radius=0.625, y radius=0.214];
\draw[fcS, line width=0.6pt] (2.12,0.547) -- (2.686,1.224);
\path plot[only marks, mark=*, mark size=0.5pt, mark options={white}] coordinates {(2.686,1.224) (3.253,2.049) (3.819,2.873) (4.129,3.367) (4.09,3.411) (4.051,3.455) (4.012,3.5) (3.973,3.544) (3.934,3.588) (3.895,3.633) (3.856,3.677) (3.817,3.721) (3.778,3.766) (3.739,3.81) (3.7,3.854) (3.661,3.899) (3.622,3.943) (3.583,3.987) (3.544,4.032) (3.505,4.076) (3.466,4.12) (3.427,4.165) (3.388,4.209) (3.349,4.253) (3.31,4.298) (3.271,4.342) (3.232,4.386) (3.193,4.431) (3.154,4.475) (3.115,4.519) (3.076,4.564) (3.037,4.608) (2.998,4.652) (2.959,4.696) (2.92,4.741) (2.881,4.785) (2.842,4.829) (2.803,4.874) (2.764,4.918) (2.725,4.962) (2.686,5.007) (2.647,5.051) (2.608,5.095) (2.569,5.14) (2.53,5.184) (2.491,5.228) (2.452,5.273) (2.413,5.317) (2.374,5.361) (2.335,5.406) (2.296,5.45) (2.257,5.494) (2.218,5.539) (2.179,5.583) (2.14,5.627)};
\fill[fcS] (2.12,0.547) circle [radius=1.1pt];
\filldraw[fill=fcL, draw=white, line width=0.3pt] (2.686,1.224) circle [radius=1.4pt];
\draw[fcA, line width=0.5pt] (2.752,1.179) -- (2.81,1.14) -- (3.66,2.376) -- (3.602,2.416);
\node[anchor=north, rotate=55.51, inner sep=1.5pt, text=fcA] at (3.235,1.758) {$A(t)$};
\filldraw[fill=fcA, draw=white, line width=0.3pt] (3.536,2.461) circle [radius=1.2pt];
\node[anchor=west, text=fcInk] at (3.126,0.984) {redshift};
\node[anchor=west, text=fcInk] at (2.929,4.917) {blueshift};
\node[anchor=south, rotate=-48.657, inner sep=2.5pt, text=fcL!78!black] at (3.619,3.947) {Bob};
\node[anchor=south, rotate=90, inner sep=2pt, text=fcS] at (2.12,2.605) {Alice};
\end{scope}
\node[anchor=base] at (0.665,6.55) {(a) Orbit};
\node[anchor=base] at (3.13,6.55) {(b) Radial trip};
\draw[fcO!55, line width=0.6pt] (0.665,6.12) ellipse [x radius=0.38, y radius=0.16];
\shade[ball color=fcS!80] (0.665,6.12) circle [radius=0.08];
\begin{scope}[shift={(0.826,5.975)}, rotate=11.108, scale=0.19]
\fill[fcO!40] (-0.5,-0.1) -- (-0.98,0) -- (-0.5,0.1) -- cycle;
\fill[fcO!65!black] (-0.5,0.15) -- (-0.8,0.44) -- (-0.12,0.15) -- cycle (-0.5,-0.15) -- (-0.8,-0.44) -- (-0.12,-0.15) -- cycle;
\filldraw[fill=fcO, draw=white, line width=0.25pt] (-0.5,-0.19) -- (0.1,-0.19) .. controls (0.42,-0.17) and (0.6,-0.07) .. (0.68,0) .. controls (0.6,0.07) and (0.42,0.17) .. (0.1,0.19) -- (-0.5,0.19) -- cycle;
\fill[white] (0.1,0) circle [radius=0.08];
\end{scope}
\draw[fcL!55, line width=0.6pt, rounded corners=1.6pt, -{Stealth[length=2.6pt, width=2.2pt]}] (2.29,6.21) -- (4.145,6.21) -- (4.145,6.03) -- (2.29,6.03);
\shade[ball color=fcS!80] (2.12,6.12) circle [radius=0.08];
\begin{scope}[shift={(3.25,6.21)}, rotate=0, scale=0.2]
\fill[fcL!40] (-0.5,-0.1) -- (-0.98,0) -- (-0.5,0.1) -- cycle;
\fill[fcL!65!black] (-0.5,0.15) -- (-0.8,0.44) -- (-0.12,0.15) -- cycle (-0.5,-0.15) -- (-0.8,-0.44) -- (-0.12,-0.15) -- cycle;
\filldraw[fill=fcL, draw=white, line width=0.25pt] (-0.5,-0.19) -- (0.1,-0.19) .. controls (0.42,-0.17) and (0.6,-0.07) .. (0.68,0) .. controls (0.6,0.07) and (0.42,0.17) .. (0.1,0.19) -- (-0.5,0.19) -- cycle;
\fill[white] (0.1,0) circle [radius=0.08];
\end{scope}
\begin{axis}[name=C, panel, height=1.2cm, at={(5.8cm,5.08cm)}, xmin=0, xmax=28, ymin=0, ymax=10.6,
  xtick={0,14,28}, ytick={0,4,8}, xlabel={Bob's time $t/d_0$}, ylabel={Age $A/d_0$}, title={(c) Bob's causal age}]
\addplot[fcO, line width=0.4pt] coordinates {(0,0) (1.081,1.081) (1.081,0.541) (1.622,1.081) (1.622,0.541) (2.163,1.081) (2.163,0.541) (2.703,1.081) (2.703,0.541) (3.244,1.081) (3.244,0.541) (3.784,1.081) (3.784,0.541) (4.325,1.081) (4.325,0.541) (4.866,1.081) (4.866,0.541) (5.406,1.081) (5.406,0.541) (5.947,1.081) (5.947,0.541) (6.488,1.081) (6.488,0.541) (7.028,1.081) (7.028,0.541) (7.569,1.081) (7.569,0.541) (8.109,1.081) (8.109,0.541) (8.65,1.081) (8.65,0.541) (9.191,1.081) (9.191,0.541) (9.731,1.081) (9.731,0.541) (10.272,1.081) (10.272,0.541) (10.813,1.081) (10.813,0.541) (11.353,1.081) (11.353,0.541) (11.894,1.081) (11.894,0.541) (12.434,1.081) (12.434,0.541) (12.975,1.081) (12.975,0.541) (13.516,1.081) (13.516,0.541) (14.056,1.081) (14.056,0.541) (14.597,1.081) (14.597,0.541) (15.138,1.081) (15.138,0.541) (15.678,1.081) (15.678,0.541) (16.219,1.081) (16.219,0.541) (16.759,1.081) (16.759,0.541) (17.3,1.081) (17.3,0.541) (17.841,1.081) (17.841,0.541) (18.381,1.081) (18.381,0.541) (18.922,1.081) (18.922,0.541) (19.463,1.081) (19.463,0.541) (20.003,1.081) (20.003,0.541) (20.544,1.081) (20.544,0.541) (21.084,1.081) (21.084,0.541) (21.625,1.081) (21.625,0.541) (22.166,1.081) (22.166,0.541) (22.706,1.081) (22.706,0.541) (23.247,1.081) (23.247,0.541) (23.788,1.081) (23.788,0.541) (24.328,1.081) (24.328,0.541) (24.869,1.081) (24.869,0.541) (25.409,1.081) (25.409,0.541) (25.95,1.081) (25.95,0.541) (26.491,1.081) (26.491,0.541) (27.031,1.081) (27.031,0.541) (27.572,1.081) (27.572,0.541) (28,0.969)};
\addplot[fcL, line width=0.5pt] coordinates {(0,0) (7.831,7.831) (7.831,3.915) (11.746,7.831) (11.746,3.915) (14.114,6.284) (14.114,2.368) (14.384,2.638) (14.384,0.27) (14.654,0.539) (14.654,0.27) (14.923,0.539) (14.923,0.27) (15.193,0.539) (15.193,0.27) (15.462,0.539) (15.462,0.27) (15.732,0.539) (15.732,0.27) (16.001,0.539) (16.001,0.27) (16.271,0.539) (16.271,0.27) (16.54,0.539) (16.54,0.27) (16.81,0.539) (16.81,0.27) (17.079,0.539) (17.079,0.27) (17.349,0.539) (17.349,0.27) (17.619,0.539) (17.619,0.27) (17.888,0.539) (17.888,0.27) (18.158,0.539) (18.158,0.27) (18.427,0.539) (18.427,0.27) (18.697,0.539) (18.697,0.27) (18.966,0.539) (18.966,0.27) (19.236,0.539) (19.236,0.27) (19.505,0.539) (19.505,0.27) (19.775,0.539) (19.775,0.27) (20.045,0.539) (20.045,0.27) (20.314,0.539) (20.314,0.27) (20.584,0.539) (20.584,0.27) (20.853,0.539) (20.853,0.27) (21.123,0.539) (21.123,0.27) (21.392,0.539) (21.392,0.27) (21.662,0.539) (21.662,0.27) (21.931,0.539) (21.931,0.27) (22.201,0.539) (22.201,0.27) (22.471,0.539) (22.471,0.27) (22.74,0.539) (22.74,0.27) (23.01,0.539) (23.01,0.27) (23.279,0.539) (23.279,0.27) (23.549,0.539) (23.549,0.27) (23.818,0.539) (23.818,0.27) (24.088,0.539) (24.088,0.27) (24.357,0.539) (24.357,0.27) (24.627,0.539) (24.627,0.27) (24.897,0.539) (24.897,0.27) (25.166,0.539) (25.166,0.27) (25.436,0.539) (25.436,0.27) (25.705,0.539) (25.705,0.27) (25.975,0.539) (25.975,0.27) (26.244,0.539) (26.244,0.27) (26.514,0.539) (26.514,0.27) (26.783,0.539) (26.783,0.27) (27.053,0.539) (27.053,0.27) (27.323,0.539) (27.323,0.27) (27.592,0.539) (27.592,0.27) (27.862,0.539) (27.862,0.27) (28,0.408)};
\draw[fcA, line width=0.9pt] (axis cs:9.79,0) -- (axis cs:9.79,5.874);
\node[anchor=east, text=fcA, inner sep=1.5pt] at (axis cs:9.75,2.7) {$A(t)$};
\node[anchor=north west, text=fcL!78!black, inner sep=1.5pt] at (axis cs:0,10.6) {radial};
\draw[fcMid, line width=0.3pt] (axis cs:20,0) rectangle (axis cs:22.2,1.7) (axis cs:20,1.7) -- (axis cs:15.6,3.5) (axis cs:22.2,1.7) -- (axis cs:27.4,3.5);
\end{axis}
\begin{axis}[scale only axis, width=1.096cm, height=0.74cm, at={(7.249cm,5.476cm)}, anchor=south west, xmin=20, xmax=22.2, ymin=0, ymax=1.75,
  xtick=\empty, ytick=\empty, axis background/.style={fill=white}, axis line style={fcMid, line width=0.3pt}]
\addplot[fcO, line width=0.6pt] coordinates {(19.463,0.541) (20.003,1.081) (20.003,0.541) (20.544,1.081) (20.544,0.541) (21.084,1.081) (21.084,0.541) (21.625,1.081) (21.625,0.541) (22.166,1.081) (22.166,0.541) (22.706,1.081)};
\addplot[fcL, line width=0.6pt] coordinates {(19.775,0.27) (20.045,0.539) (20.045,0.27) (20.314,0.539) (20.314,0.27) (20.584,0.539) (20.584,0.27) (20.853,0.539) (20.853,0.27) (21.123,0.539) (21.123,0.27) (21.392,0.539) (21.392,0.27) (21.662,0.539) (21.662,0.27) (21.931,0.539) (21.931,0.27) (22.201,0.539)};
\node[anchor=north, text=fcO, inner sep=1.5pt, font=\scriptsize] at (axis cs:21.1,1.75) {orbit};
\end{axis}
\begin{axis}[name=D, panel, width=1.45cm, height=1.2cm, at={(5.8cm,2.63cm)}, xmin=-8.3, xmax=0, ymin=0, ymax=1.2,
  xtick={-8,-4,0}, xticklabels={$8{\times}$,$4{\times}$,\makebox[0pt][r]{$0$}}, ytick={1.04,0.78,0.42,0.16}, yticklabels={Alice,Bob,Alice,Bob}, ytick style={draw=none},
  xlabel={Mean age}, title={(d) Mean age and rate}, title style={at={(axis description cs:0.8966,1)}}]
\filldraw[fill=fcO!20, draw=fcO, line width=0.4pt] (axis cs:-2.772,0.96) rectangle (axis cs:0,1.12);
\filldraw[fill=fcO, draw=fcO, line width=0.4pt] (axis cs:-0.361,0.7) rectangle (axis cs:0,0.86);
\filldraw[fill=fcL!20, draw=fcL, line width=0.4pt] (axis cs:-8.084,0.34) rectangle (axis cs:0,0.5);
\filldraw[fill=fcL, draw=fcL, line width=0.4pt] (axis cs:-4.541,0.08) rectangle (axis cs:0,0.24);
\end{axis}
\begin{axis}[panel, width=0.98cm, height=1.2cm, at={(7.42cm,2.63cm)}, xmin=0, xmax=5.6, ymin=0, ymax=1.2,
  xtick={0,4}, xticklabels={\makebox[0pt][l]{$0$},$4{\times}$}, ytick=\empty, xlabel={Average rate}]
\filldraw[fill=fcO!20, draw=fcO, line width=0.4pt] (axis cs:0,0.96) rectangle (axis cs:0.361,1.12);
\filldraw[fill=fcO, draw=fcO, line width=0.4pt] (axis cs:0,0.7) rectangle (axis cs:2.769,0.86);
\filldraw[fill=fcL!20, draw=fcL, line width=0.4pt] (axis cs:0,0.34) rectangle (axis cs:0.992,0.5);
\filldraw[fill=fcL, draw=fcL, line width=0.4pt] (axis cs:0,0.08) rectangle (axis cs:4.512,0.24);
\node[anchor=east, text=fcO, inner sep=1.5pt] at (axis cs:5.6,1.03) {orbit};
\node[anchor=east, text=fcL!78!black, inner sep=1.5pt] at (axis cs:5.6,0.43) {radial};
\end{axis}
\begin{axis}[name=E, panel, height=0.7cm, at={(5.8cm,0.68cm)}, xmode=log, ymode=log, xmin=25, xmax=40000, ymin=5e-5, ymax=40,
  xtick={100,1000,10000}, xticklabels={$10^2$,$10^3$,$10^4$}, xminorticks=false, ytick={1e-3,1e-1,1e1}, yticklabels={$10^{-5}$,$10^{-3}$,$10^{-1}$},
  xlabel={Trip length $H/d_0$}, ylabel={Relative loss}, title={(e) Zero-wait loss}]
\addplot[fill=fcL, fill opacity=0.22, draw=none, forget plot] coordinates {(43.73,13.69) (79.61,5.101) (151.4,2.262) (294.9,1.07) (581.9,0.5213) (1156,0.2573) (2304,0.1278) (4601,0.06371) (4601,0.01629) (2304,0.03263) (1156,0.06539) (581.9,0.1313) (294.9,0.2649) (151.4,0.5393) (79.61,1.118) (43.73,2.412)} --cycle;
\addplot[fill=fcO, fill opacity=0.22, draw=none, forget plot] coordinates {(36.04,0.1569) (71.92,0.07476) (143.7,0.04105) (287.2,0.02008) (574.3,0.00959) (1148,0.004859) (2297,0.002365) (4593,0.001247) (4593,0.0003608) (2297,0.0007935) (1148,0.001514) (574.3,0.003102) (287.2,0.005712) (143.7,0.01097) (71.92,0.02602) (36.04,0.04816)} --cycle;
\addplot[fcL, thick] coordinates {(43.73,6.293) (79.61,2.694) (151.4,1.266) (294.9,0.6156) (581.9,0.3037) (1156,0.1509) (2304,0.07518) (4601,0.03753)};
\addplot[fcO, thick, densely dashed] coordinates {(36.04,0.09809) (71.92,0.04894) (143.7,0.02454) (287.2,0.01225) (574.3,0.006108) (1148,0.003055) (2297,0.001526) (4593,0.0007648)};
\node[anchor=west, text=fcInk, inner sep=1pt] at (axis cs:900,3.2) {$\propto1/H$};
\node[anchor=west, text=fcL!78!black, inner sep=2pt] at (axis cs:4700,0.0375) {radial};
\node[anchor=west, text=fcO, inner sep=2pt] at (axis cs:4700,0.00076) {orbit};
\end{axis}
\end{tikzpicture}
\caption{Circular orbit (legs to and from it omitted) versus radial round trip at $\beta=0.8$, where $d_0{}\triangleq b/C_R(1)$ is the update duration at rest. (a), (b)~Alice's rest frame for $s=100$ and trip length $H=28d_0$ on Bob's clock. Blue light rays carry the first bit of each zero-wait update to Bob (white dots). One ray is shown with the light cones at its ends, and the bracket in~(b) marks Bob's causal age $A(t)$. (c)~Bob's causal age on these trips, with the instant of~(b) in red and part of the way back enlarged. (d)~Optimal mean age and average rate of both twins on long trips, relative to rest. For Bob, the orbit and the radial trip are the two extremes (Theorem~\ref{thm:route}). (e)~Mean-age loss of zero waiting relative to the clairvoyant optimum; bands show the range over nearby trip lengths. In (d) and~(e), $s=0.01$.}
\label{fig:routes}
\end{figure}

\section{The Freshness Limit of a Doppler Channel}

At a constant rate, zero-wait updating minimizes the long-run mean age~\cite{sun2017update}. With Doppler shifts, waiting seems worthwhile: on a round trip at $80\%$ of the speed of light, the rate can jump $80$-fold at the turn. We prove that, as the trip grows longer, even perfect foresight becomes worthless: \emph{zero-wait updating, which ignores future rates, does as well as any policy that knows them}. The optimal age also has a closed form.

\begin{theorem}[Asymptotically optimal causal age]\label{thm:slow}
Let the trip grow longer but keep its shape and speeds, so that the Doppler factor at time $t\in[0,H]$ is a function $g(t/H)$ of $t/H$. If $g$ is piecewise smooth and bounded away from zero, \emph{zero-wait updating is asymptotically optimal}, even among policies that know all future rates. With $G$ the Doppler factor at a uniformly random instant and $U$ independent and uniform on $[0,1]$, it attains these minima over all policies $\pi$ up to $O(1/H)$:
\begin{itemize}
\item[(i)] The harmonic mean rate sets the minimum mean age:
\begin{equation}\label{eq:optmean}
\min_\pi\frac1H\int_0^H\!A(t)\,dt={\underbrace{\frac{3b}{2}\,\E[1/C_R(G)]}_{\triangleq A^\star\ \textup{(zero-wait)}}}+O(1/H).
\end{equation}
\item[(ii)] For all $z\ge0$, the minimum fraction of time above $z$ is
\begin{equation}\label{eq:optfraction}
\begin{aligned}
&\min_\pi\frac1H\int_0^H\!\mathbf 1\{A(t)>z\}\,dt\\
&\qquad={\underbrace{\Pr\{b(1+U)>zC_R(G)\}}_{\triangleq P^\star(z)\ \textup{(zero-wait)}}}+O(1/H).
\end{aligned}
\end{equation}
\end{itemize}
\end{theorem}
\begin{proof}
See Appendix~\ref{app:slow} for the proof.
\end{proof}

Waiting can improve freshness when service times fluctuate from update to update~\cite{sun2017update}, and preemption can improve it substantially when they are heavy-tailed~\cite{li2026taming}, because it abandons unusually slow updates. Here, the rate varies slowly, on the scale of the trip, so most consecutive updates take about the same time. In the long run, waiting only lets the age grow, and abandoning an update only wastes the bits already sent.

\begin{remark}[Beyond the Doppler channel]\label{rem:general}
Theorem~\ref{thm:slow} holds for any link whose rate $r(t/H)$ satisfies the same conditions, not only for the Doppler channel of Jarett and Cover~\cite{jarett1981asymmetries}, because the channel enters the queue~\eqref{eq:queue} only through its service rate. The rate at a uniformly random instant then replaces $C_R(G)$. One example is a satellite pass, where path loss changes the rate. For terminals at rest, Theorem~\ref{thm:slow} covers the classical AoI up to the propagation delay.
\end{remark}

\section{A Prediction: The Twin Asymmetry}

In the twin paradox~\cite{taylor1992spacetime}, Bob travels away from his twin, Alice, and returns. Each sees the other leave and return, so the motion looks symmetric, yet Bob comes back younger. We ask the same question about information: if the twins send each other status updates during the trip, who has the fresher information about the other? Symmetry again suggests a tie: on a straight round trip at constant speed, both even see the same redshift and then the same blueshift. Moreover, the twins share no \emph{now} at which to compare the two causal ages. We compare them over the whole trip instead, each on the receiver's own clock, and prove that the symmetry is only apparent: on long trips, Bob has fresher information than Alice whatever the trajectory, both on average and at every age threshold. \emph{The twin who ages less also has the younger information.} The reason is geometric: over the trip, Bob receives larger Doppler factors than Alice (Lemma~\ref{lem:doppler}), and a larger Doppler factor means a higher rate and thus, by Theorem~\ref{thm:slow}, a smaller age (Theorem~\ref{thm:twin}).

Specifically, Alice stays at the spatial origin, and Bob follows a closed trajectory $\mathbf x(u)$ that starts and ends at her, where $u$ is the time in her rest frame and $c=1$. Let $v\triangleq\|\dot{\mathbf x}\|$ be his speed and $q\triangleq\frac{d}{du}\|\mathbf x\|$ his radial velocity, positive when he recedes. The signals that Bob emits at $u$ reach Alice with Doppler factor $g_A$, and he receives hers with factor $g_B$~\cite{jackson1999classical}:
\begin{equation}\label{eq:twin-doppler}
g_A=\frac{\sqrt{1-v^2}}{1+q},\qquad g_B=\frac{1-q}{\sqrt{1-v^2}}.
\end{equation}
Two effects favor Bob. First, \eqref{eq:twin-doppler} gives $g_A\le g_B$ at every point of the trajectory, because $|q|\le v$. Second, what Bob emits during $dt_B$ of his time reaches Alice over $dt_A=dt_B/g_A$ of hers, so redshift lasts longer and blueshift shorter on her clock. Lemma~\ref{lem:doppler} combines both effects.
\begin{lemma}[Doppler order]\label{lem:doppler}
For every closed trajectory $\mathbf x$ with $v\le v_{\max}<1$, let the random variables $G_A$ and $G_B$ be the values of $g_A$ and $g_B$ received at a uniformly random instant of the trip on Alice's and Bob's clocks, respectively. Then Bob receives stochastically larger Doppler factors than Alice:
\begin{equation}\label{eq:doppler-order}
\Pr\{G_B>y\}\ge\Pr\{G_A>y\}\quad\text{for every }y,
\end{equation}
with equality for all $y$ if and only if $v=0$ a.e.
\end{lemma}
\begin{proof}
See Appendix~\ref{app:twin} for the proof.
\end{proof}
Theorem~\ref{thm:slow} applies in both directions, with the same $B$, $s$, and $b$: $G$ is $G_B$ at Bob and $G_A$ at Alice. With $a(g)\triangleq3b/(2C_R(g))$, \eqref{eq:optmean} gives $A_B^\star=\E[a(G_B)]$ and $A_A^\star=\E[a(G_A)]$, and~\eqref{eq:optfraction} gives $P_B^\star(z)$ and $P_A^\star(z)$ likewise. A larger Doppler factor raises neither $a(g)$ nor $\Pr\{b(1+U)>zC_R(g)\}$, so Lemma~\ref{lem:doppler} decides in Bob's favor. For bits, \cite{kovacevic2024twin} assumes constant speed and high power; for freshness, we need neither:

\begin{theorem}[Twin asymmetry]\label{thm:twin}
\emph{For every closed trajectory $\mathbf x$ and every SNR $s>0$}, the following assertions hold if $v\le v_{\max}<1$ and $v$ and $q$ are piecewise smooth:
\begin{itemize}
\item[(i)] Bob's information is fresher on average: $A_B^\star\le A_A^\star$, with equality if and only if $v=0$ a.e.
\item[(ii)] It is fresher at every threshold $z\ge0$: $P_B^\star(z)\le P_A^\star(z)$.
\end{itemize}
\end{theorem}
\begin{proof}
See Appendix~\ref{app:twin} for the details.
\end{proof}

\begin{remark}[Beyond the Gaussian channel]\label{rem:channel}
Theorem~\ref{thm:twin} holds for any channel whose rate is a smooth and strictly increasing function of the Doppler factor, because Lemma~\ref{lem:doppler} involves no channel: the asymmetry comes from the geometry alone.
\end{remark}

We next ask how much Bob's trajectory matters. For the twins themselves, only his speed counts: at constant speed $\beta\in(0,1)$, Alice ages $\gamma\triangleq(1-\beta^2)^{-1/2}$ times as much as Bob on every closed trajectory. For their information, the trajectory matters greatly: with enough laps around Alice (Fig.~\ref{fig:routes}(a)), $A_A^\star/A_B^\star>\gamma^2$, which diverges as $\beta\to1$, but on a radial round trip (Fig.~\ref{fig:routes}(b)), $A_A^\star/A_B^\star<1+\beta<2$ however fast Bob flies (Appendix~\ref{app:twin}).

Bob's advantage over Alice thus depends on his trajectory, and so does the age of his own information. We therefore ask which trajectory keeps his information the freshest at a given speed. Intuition suggests the one with the highest average rate $\bar r_B\triangleq\E[C_R(G_B)]$: between the twins, Bob has both the higher rate (Lemma~\ref{lem:doppler}) and the fresher information (Theorem~\ref{thm:twin}). Among Bob's own trajectories at the same constant speed, however, we prove a reversal: \emph{the one that brings him the most bits keeps his information the stalest on average}.

\begin{theorem}[Rate--freshness reversal]\label{thm:route}
Among the trajectories of Theorem~\ref{thm:twin} with the same constant speed $v=\beta\in(0,1)$, the highest average rate comes with the stalest information: Bob's average rate and optimal mean age satisfy
\begin{equation}\label{eq:route}
\begin{aligned}
C_R(\gamma)&<\bar r_B\le\tfrac12\big[C_R(\gamma(1-\beta))+C_R(\gamma(1+\beta))\big],\\
{\underbrace{a(\gamma)}_{\textup{long orbit}}}&<A_B^\star\le{\underbrace{\tfrac12\big[a(\gamma(1-\beta))+a(\gamma(1+\beta))\big]}_{\textup{radial trip}}}.
\end{aligned}
\end{equation}
Purely radial motion attains both upper bounds, and no other motion attains either. Trips that circle Alice approach both lower bounds as the number of laps grows.
\end{theorem}
\begin{proof}
See Appendix~\ref{app:twin} for the proof.
\end{proof}

Theorem~\ref{thm:route} thus identifies the best and the worst trajectories at speed $\beta$: long orbits approach the freshest information although they bring Bob the fewest bits, and radial motion gives the stalest although it brings him the most. Fig.~\ref{fig:routes}(a) and~(b) show why. In orbit, Bob receives Alice's updates steadily, always at the Doppler factor $\gamma$. On the radial trip, he receives few on the way out, at $\gamma(1-\beta)$, and a dense fan on the way back, at $\gamma(1+\beta)$. The way back more than makes up for the missed bits, but it cannot undo the time spent with stale information (Fig.~\ref{fig:routes}(c)).

Mathematically, the reason is convexity. At equal speed, Bob's mean Doppler factor is always $\gamma$, and only its spread differs. Since $C_R(g)$ and $a(g)$ are strictly convex, both averages exceed their values at $\gamma$ and peak under radial motion.

\section{Numerical Results}\label{sec:numerical}

Unless stated otherwise, we set the SNR at rest to $s=0.01$ and Bob's speed to $\beta=0.8$, with $d_0$ the update duration at rest. Fig.~\ref{fig:routes}(e) tests Theorem~\ref{thm:slow} on the radial round trip, where the rate jumps $80$-fold at the turn. Even there, the mean-age loss of zero-wait updating relative to the clairvoyant optimum, found by dynamic programming, decays as $1/H$. At the orbit's constant rate, a smaller $1/H$ loss remains, because a short initial wait helps on a finite trip (Appendix~\ref{app:slow}).

Fig.~\ref{fig:routes}(d) compares the twins. On either trajectory, Bob has a higher average rate and a lower mean age than Alice. Yet compared with a long orbit, the radial trip gives him $1.63$ times the average rate, but $12.57$ times the mean age. This price grows with speed: the age ratio diverges as $2\gamma^3\ln(s\gamma)/s$ (Appendix~\ref{app:twin}), whereas the rate ratio stays below two at any SNR. At $s=0.01$, it peaks at $1.92$ near $\gamma=6$ and falls back toward one. Near light speed, Bob gives up freshness for almost no relative gain in rate. Simulations with $H=10^4d_0$ match these bars within $0.2\%$.

The radial trip is worse on average, but not throughout. On the way out, Bob's age climbs to $7.8d_0$, over seven times its peak on the orbit (Fig.~\ref{fig:routes}(c), $s=100$). On the way back, his information soon becomes fresher than it is on the orbit even right after a delivery, but by then the way out has set the mean.

\section{Conclusion}

Relativity takes away the universal \emph{now} but leaves the causal order. We have shown that this order and the receiver's own clock suffice to give information a definite age: the time since the freshest decoded update could first have arrived. A high average rate does not keep this age low: on a round trip, bits missed on the way out can be recovered on the way home, but time spent far behind the causal frontier cannot. Links between moving terminals should thus be judged by causal age as well as rate. As networks reach beyond Earth, what is happening far away \emph{now} gives way to a question that all observers answer alike: how far a receiver lags behind the light.

\section*{Acknowledgment}
The authors verified all results and are fully responsible for this paper. ChatGPT (OpenAI), Gemini (Google), and Claude (Anthropic) helped with language polishing, code, and figures.

\providecommand{\swapquote}[1]{#1\textquoteright\,}

\appendices

\section{Proof of Lemma~\ref{lem:frontier}}\label{app:frontier}

We work in one inertial frame, set $c=1$, and write $z_S(\sigma)=(T_S(\sigma),\mathbf X_S(\sigma))$ and $z_R(t)=(T_R(t),\mathbf X_R(t))$. The source event $z_S(\sigma)$ can influence $R$ by time $t$ if and only if
\begin{equation}\label{eq:reach}
\chi(t,\sigma)\triangleq T_R(t)-T_S(\sigma)-\|\mathbf X_R(t)-\mathbf X_S(\sigma)\|\ge0.
\end{equation}

\emph{Parts (i) and (iii).} Both terminals move slower than light, so the continuous function $\chi$ is strictly increasing in $t$ and strictly decreasing in $\sigma$. Coordinate time advances at least as fast as proper time, so $\chi(t,\sigma)\to-\infty$ as $\sigma\to\infty$. Since $S$ is visible to $R$ at $t=0$, for every $t\ge0$ there is a $\sigma$ with $\chi(t,\sigma)\ge0$. Hence $\chi(t,\cdot)$ has a unique zero, which is $F(t)$ by~\eqref{eq:frontier}, and $F$ inherits the continuity of $\chi$. For $t_1<t_2$, we have $\chi(t_2,F(t_1))>\chi(t_1,F(t_1))=0$, so $F(t_2)>F(t_1)$. Finally, let $\sigma=F(t)$. The increasing function $\chi(\cdot,\sigma)$ vanishes at $t$, so $t$ is the earliest receiver time at which $z_S(\sigma)$ can influence $R$, i.e., $V_R(z_S(\sigma))=t=F^{-1}(\sigma)$. If $\sigma$ exceeds every $F(t)$, the event $z_S(\sigma)$ never reaches $R$ and has no age there.

\emph{Part (ii).} Let $\ell_S(\sigma)$ and $\ell_R(t)$ be the lengths of the spatial paths of $S$ and $R$ up to $\sigma$ and $t$, measured from a fixed instant. Take $t_1\le t_2$, let $\sigma_i=F(t_i)$, and write $f|_a^b=f(b)-f(a)$. Subtracting $\chi(t_1,\sigma_1)=0$ from $\chi(t_2,\sigma_2)=0$ and applying the triangle inequality to the two distances gives
\begin{align}
(T_R-\ell_R)\big|_{t_1}^{t_2}&\le(T_S+\ell_S)\big|_{\sigma_1}^{\sigma_2},\label{eq:acinverse}\\
(T_S-\ell_S)\big|_{\sigma_1}^{\sigma_2}&\le(T_R+\ell_R)\big|_{t_1}^{t_2}.\label{eq:acfrontier}
\end{align}
All four functions are locally absolutely continuous, because the worldlines are, and strictly increasing, because both terminals move slower than light. Hence~\eqref{eq:acinverse} makes $(T_R-\ell_R)\circ F^{-1}$ locally absolutely continuous on the range of $F$, and~\eqref{eq:acfrontier} makes $(T_S-\ell_S)\circ F$ locally absolutely continuous. For a strictly increasing, locally absolutely continuous function $f$, every Borel set $E$ in its range has Lebesgue measure $\int_{f^{-1}(E)}f'$, so $f^{-1}$ is locally absolutely continuous if and only if $f'>0$ a.e. The functions $T_R-\ell_R$ and $T_S-\ell_S$ meet this condition, again because both terminals move slower than light. Composing with their inverses shows that $F^{-1}$ and $F$ are locally absolutely continuous, so $F(t_2)-F(t_1)=\int_{t_1}^{t_2}g(t)\,dt$. The same criterion with $f=F$ gives $g>0$ a.e.

\section{Proof of Theorem~\ref{thm:slow}}\label{app:slow}

We first compare every policy with zero-wait updating on a trip of fixed length, and then let the trip grow. The rate enters only through $d(t)\triangleq b/r(t)$, the time that an update would take at the current rate. Let $\Phi(y)\triangleq\Pr\{1+U\le y\}=\min\{(y-1)^+,1\}$, and let $\mathrm{TV}(d)$ be the total variation of $d$ on $[0,H]$, i.e., the total amount by which it rises and falls.

\begin{lemma}[Finite trip]\label{lem:finite}
Let $d$ be bounded away from zero, with $d\le\bar d$ and $\mathrm{TV}(d)<\infty$. Every policy satisfies, for every $z\ge0$,
\begin{gather}
\int_0^H\!\!A(t)\,dt\ge\frac32\int_0^H\!\!d(t)\,dt-\frac{9\bar d^2+30\bar d\,\mathrm{TV}(d)}{4},\label{eq:bv}\\
\int_0^H\!\!\mathbf 1\{A(t)\le z\}\,dt\le\int_0^H\!\!\Phi\big(z/d(t)\big)\,dt+4\bar d+4\mathrm{TV}(d).\label{eq:bvdist}
\end{gather}
Under zero-wait updating, the left side of~\eqref{eq:bv} differs from $\frac32\int_0^Hd(t)\,dt$ by at most $4\bar d^2+4\bar d\,\mathrm{TV}(d)$, and the left side of~\eqref{eq:bvdist} from $\int_0^H\Phi(z/d(t))\,dt$ by at most $2\bar d+4\mathrm{TV}(d)$.
\end{lemma}

\begin{proof}[Proof of Theorem~\ref{thm:slow}]
Here, $d(t)=b/C_R(g(t/H))$. Since $g$ is piecewise smooth and bounded away from zero, $d$ satisfies the conditions of Lemma~\ref{lem:finite}. Neither $\bar d$ nor $\mathrm{TV}(d)$ depends on $H$, because a longer trip only stretches $d$ in time. A time average is an expectation at a uniformly random instant, so $\frac1H\int_0^Hd(t)\,dt=\E[b/C_R(G)]$ and $\frac1H\int_0^H\Phi(z/d(t))\,dt=\Pr\{b(1+U)\le zC_R(G)\}$. Dividing~\eqref{eq:bv} and~\eqref{eq:bvdist} by $H$ thus gives parts~(i) and~(ii). The constants do not depend on $z$. The same zero-wait policy thus comes within $(6\bar d+8\mathrm{TV}(d))/H$ of the minimum fraction of time above every threshold, although the minimizing policy may be tailored to each threshold. The argument needs only a piecewise smooth rate that is bounded away from zero, so it also proves Remark~\ref{rem:general}.
\end{proof}

\begin{proof}[Proof of Lemma~\ref{lem:finite}]
\emph{Reduction to serial schedules.} Let $\Lambda(t)\triangleq\int_0^tdu/d(u)$ be the number of updates that the link can carry by time $t$, so that each update needs one unit of $\Lambda$. Fix a policy and a sample path. An update that is never delivered, or is delivered together with or after a fresher one, never lowers the age, so we discard it. Let $D_1<\dots<D_N$ be the times in $[0,H]$ at which the remaining updates are delivered, and $V_1<\dots<V_N$ their virtual generation times. Updates $j,\dots,k$ receive all their service between $V_j$ and $D_k$, so $\Lambda(D_k)-\Lambda(V_j)\ge k-j+1$ for all $j\le k$. Now serve the same updates one at a time, in order, and as early as possible. Update $k$ is then complete when $\Lambda$ reaches $\max_{j\le k}\big(\Lambda(V_j)+k-j+1\big)\le\Lambda(D_k)$, i.e., no later than $D_k$, and its service starts no earlier than $V_k$. If each update is also generated only when its service starts, its timestamp becomes fresher and its delivery does not change. The age thus does not increase at any time.

It therefore suffices to consider \emph{serial schedules}, in which update $k$ is generated at a time $a_k\ge D_{k-1}$, with $D_0=0$, and served without interruption on $J_k=[a_k,D_k]$, where $\Lambda(D_k)-\Lambda(a_k)=1$. Zero-wait updating is the serial schedule with $a_k=D_{k-1}$. A serial schedule delivers at most $\Lambda(H)$ updates. For each number of deliveries, the serial schedules form a compact set on which both criteria are continuous, so the minima in Theorem~\ref{thm:slow} exist.

\emph{Cycles.} Let $\delta_k\triangleq D_k-a_k$ be the duration of update~$k$. Since $\int_{J_k}dt/d(t)=1$, $\delta_k=\int_{J_k}d(t)\,dt/d(t)$ is an average of $d$ over $J_k$ with density $1/d(t)$, so $\delta_k\le\bar d$. The intervals $J_k$ are ordered, so $\sum_{k\ge2}|d(t_k)-d(t_{k-1})|\le\mathrm{TV}(d)$ for all points $t_k\in J_k$. Averaging each $t_k$ over $J_k$ with this density gives $\sum_{k\ge2}|\delta_k-\delta_{k-1}|\le\mathrm{TV}(d)$. On the cycle $I_k=(D_{k-1},D_k]$, $k\ge2$, the age rises from $\delta_{k-1}$ at unit rate, and the cycle has length $x_k\triangleq D_k-D_{k-1}\ge\delta_k$. Let $\eta_k$ be the variation of $d$ on $I_k$, so $\sum_k\eta_k\le\mathrm{TV}(d)$.

\emph{Mean age.} The area under the age on $I_k$ is $Q_k=\delta_{k-1}x_k+x_k^2/2$. If $x_k\ge3\bar d$, then $Q_k\ge\frac32\bar dx_k\ge\frac32\int_{I_k}d\,dt$. Otherwise,
\begin{equation}
\begin{aligned}
Q_k-\tfrac32\delta_kx_k&=(\delta_{k-1}-\delta_k)x_k+\tfrac12x_k(x_k-\delta_k)\\
&\ge-3\bar d\,|\delta_k-\delta_{k-1}|,
\end{aligned}
\end{equation}
and $\big|\int_{I_k}d\,dt-\delta_kx_k\big|\le\eta_kx_k\le3\bar d\eta_k$, because $\delta_k$ is an average of $d$ over a part of $I_k$. Summing over $k\ge2$ gives $\sum_{k\ge2}Q_k\ge\frac32\int_{D_1}^{D_N}d\,dt-\frac{15}2\bar d\,\mathrm{TV}(d)$. On the initial interval $[0,D_1]$ and on the final interval $[D_N,H]$, each of some length $x$, the area under the age is at least $x^2/2$, whereas $\frac32\int d\,dt\le\frac32\bar dx$, so each interval loses at most $\frac98\bar d^2$. If no update is delivered, $[0,H]$ is the only such interval. Adding all contributions proves~\eqref{eq:bv}.

Under zero-wait updating, $I_k=J_k$ and $x_k=\delta_k$, so $Q_k$ differs from $\frac32\delta_k^2$ by at most $\bar d\,|\delta_k-\delta_{k-1}|$, and $\frac32\delta_k^2$ differs from $\frac32\int_{I_k}d\,dt$ by at most $\frac32\bar d\eta_k$. These differences add up to at most $\frac52\bar d\,\mathrm{TV}(d)$. The initial and final intervals are at most $\bar d$ long. On each of them, both the area under the age and $\frac32\int d\,dt$ lie between $0$ and $\frac32\bar d^2$, which adds at most $3\bar d^2$.

\emph{Fraction of time.} If $z\ge2\bar d$, then $\Phi(z/d(t))=1$ for all $t$, so~\eqref{eq:bvdist} is trivial, and under zero-wait updating the age never exceeds $z$. Now let $z<2\bar d$. On $I_k$, $k\ge2$, the age is at most $z$ for the time $m_k=\min\{(z-\delta_{k-1})^+,x_k\}$. Let $\mu_k$, $M_k$, and $\eta_k'$ be the infimum, the supremum, and the variation of $d$ on $[a_{k-1},D_k]$. This interval contains $J_{k-1}$ and $J_k$, so $\delta_{k-1}$ and $\delta_k$ lie between $\mu_k$ and $M_k\le\mu_k+\eta_k'$. The intervals $[a_{k-1},D_k]$ with even $k$ do not overlap, and neither do those with odd $k$, so $\sum_k\eta_k'\le2\mathrm{TV}(d)$.

For the upper bound, let $w=(z-M_k)^+$. Since $\delta_{k-1}\ge M_k-\eta_k'$, we have $m_k\le\min\{w,x_k\}+\eta_k'$. Since $\Phi$ is nondecreasing and $d\le M_k$ on $I_k$,
\begin{equation}
\int_{I_k}\!\Phi\Big(\frac{z}{d(t)}\Big)dt\ge x_k\Phi\Big(\frac{z}{M_k}\Big)=\min\Big\{\frac{x_kw}{M_k},x_k\Big\}.
\end{equation}
If $w\ge M_k$ or $x_k\ge M_k$, the right side is at least $\min\{w,x_k\}$. Otherwise, it equals $x_kw/M_k$, which is smaller than $w$ by at most $M_k-x_k\le M_k-\delta_k\le\eta_k'$. In all cases, $m_k\le\int_{I_k}\Phi(z/d)\,dt+2\eta_k'$. On the initial and final intervals, the age rises at unit rate from a nonnegative value, so on each of them it is at most $z$ for a time of at most $z<2\bar d$. Summing over all intervals proves~\eqref{eq:bvdist}.

Under zero-wait updating, $x_k=\delta_k$. Let $w=(z-\mu_k)^+$. Since $\delta_{k-1}\le\mu_k+\eta_k'$, we have $m_k\ge\min\{w,\delta_k\}-\eta_k'$. Since $d\ge\mu_k$ on $I_k$, $\int_{I_k}\Phi(z/d)\,dt$ is at most $\delta_k\Phi(z/\mu_k)=\min\{\delta_kw/\mu_k,\delta_k\}$. If $w\ge\mu_k$, this bound equals $\delta_k$, and $\min\{w,\delta_k\}\ge\mu_k$. If $w<\mu_k$, it equals $\delta_kw/\mu_k$, and $\min\{w,\delta_k\}=w$. In both cases, it exceeds $\min\{w,\delta_k\}$ by at most $\delta_k-\mu_k\le\eta_k'$, so $\int_{I_k}\Phi(z/d)\,dt\le m_k+2\eta_k'$. The initial and final intervals add at most $2\bar d$, because each of them is at most $\bar d$ long.
\end{proof}

\emph{Constant rate.} Section~\ref{sec:numerical} states that a short initial wait helps on a finite trip. To see this, let $d$ be constant and $H=nd$ with an integer $n\ge2$. Under zero-wait updating, the age rises from $0$ to $d$ on the first interval of length $d$ and from $d$ to $2d$ on each of the other $n-1$, so its average is $\frac32d-d^2/H$. In general, the $N$ deliveries of a serial schedule split $[0,H]$ into intervals of lengths $y_0,\dots,y_N$. The area under the age is $y_0^2/2\ge\frac32dy_0-\frac98d^2$ on the first interval and $dy_k+y_k^2/2$ on every later one. The latter is at least $\frac32dy_k$ for $k<N$, because then $y_k\ge d$, and at least $\frac32dy_N-\frac18d^2$ for $k=N$. No policy thus achieves a mean age below $\frac32d-\frac54d^2/H$. Waiting $d/2$ before the first update and never again attains this bound with $y_0=\frac32d$, $y_k=d$, and $y_N=\frac12d$, and saves $d^2/(4H)$.

\section{Proofs for Section~IV}\label{app:twin}

Let the trip last from $u=0$ to $u=T_0$, and let $h\triangleq\sqrt{1-v^2}$. Bob's clock advances by $h\,du$, so the trip takes him $T_B\triangleq\int_0^{T_0}h\,du$. Since $\mathbf x(0)=\mathbf x(T_0)=\mathbf 0$, we have $\int_0^{T_0}q\,du=0$, and $|q|\le v$ by the triangle inequality. What Bob emits at $u$ reaches Alice at time $u+\|\mathbf x(u)\|$, and what he receives at $u$ left her at time $u-\|\mathbf x(u)\|$. While his clock advances by $h\,du$, these two times advance by $(1+q)\,du$ and $(1-q)\,du$, which gives $g_A=h/(1+q)$ and $g_B=(1-q)/h$ in~\eqref{eq:twin-doppler}.

\begin{proof}[Proof of Lemma~\ref{lem:doppler}]
A uniformly random instant on Alice's clock corresponds to a random $u\in[0,T_0]$ with density $(1+q)/T_0$, and one on Bob's clock to a random $u$ with density $h/T_B$. Let $\E_A$ and $\E_B$ denote the expectations under these two laws, so that $\E\varphi(G_A)=\E_A\varphi(g_A)$ and $\E\varphi(G_B)=\E_B\varphi(g_B)$ for every bounded function $\varphi$. The first density is proportional to the second times $W\triangleq(1+q)/h=1/g_A$. Let $\varphi$ be nondecreasing. Then $\varphi(1/W)$ is nonincreasing in $W$, so its covariance with $W$ is at most zero. Since also $g_A\le g_B$,
\begin{equation}\label{eq:doppler-chain}
\E\varphi(G_A)=\frac{\E_B[W\varphi(1/W)]}{\E_B[W]}\le\E_B\varphi(g_A)\le\E\varphi(G_B).
\end{equation}
The choice $\varphi=\mathbf 1\{\cdot>y\}$ proves~\eqref{eq:doppler-order}. If equality holds for every $y$, then $G_A$ and $G_B$ have the same law and hence the same mean. However, $\E G_A=\frac1{T_0}\int_0^{T_0}h\,du=T_B/T_0$ and $\E G_B=\frac1{T_B}\int_0^{T_0}(1-q)\,du=T_0/T_B$ agree only if $T_B=T_0$, i.e., $v=0$ a.e. The converse is immediate.
\end{proof}

\begin{proof}[Proof of Theorem~\ref{thm:twin}]
To apply Theorem~\ref{thm:slow}, we enlarge the trip to $\lambda\mathbf x(u/\lambda)$ and let $\lambda\to\infty$, which keeps its shape and speeds. As $u$ advances, the receiving clocks of Alice and Bob advance at the rates $1+q$ and $h$. Both rates are piecewise smooth, and $|q|\le v\le v_{\max}<1$ keeps them bounded away from zero. On either clock, the Doppler factor at time $t$ is thus a piecewise smooth function of $t/H$ that is bounded away from zero, where $H$ is the duration of the trip on that clock, so Theorem~\ref{thm:slow} gives $A_A^\star$, $A_B^\star$, $P_A^\star(z)$, and $P_B^\star(z)$. Since $C_R$ is strictly increasing, $a$ is strictly decreasing, and $\Pr\{b(1+U)>zC_R(g)\}$ is nonincreasing in $g$. Lemma~\ref{lem:doppler} therefore gives $A_B^\star\le A_A^\star$ and $P_B^\star(z)\le P_A^\star(z)$. If $A_B^\star=A_A^\star$, then $G_A$ and $G_B$ have the same law, because $a$ is strictly decreasing, and Lemma~\ref{lem:doppler} gives $v=0$ a.e. The proof uses only that $C_R$ is smooth and strictly increasing, which proves Remark~\ref{rem:channel}.
\end{proof}

\emph{Bits over the whole trip.} With both links always in use, Bob also receives more bits in total, although the trip takes him less time. Alice receives $\int_0^{T_0}C_R(g_A)(1+q)\,du=BT_B\,\E_B\log_2(1+sg_A)$ bits, because $g_A(1+q)=h$, and Bob receives $\int_0^{T_0}C_R(g_B)h\,du=BT_B\,\E_B[g_B\log_2(1+sg_B)]$ bits. Here, $g_B$ and $\log_2(1+sg_B)$ increase together, $\E_Bg_B=T_0/T_B$, and $g_B\ge g_A$. Bob thus receives at least $T_0/T_B$ times as many bits as Alice.

\emph{Age ratio of the twins.} We prove the two bounds stated before Theorem~\ref{thm:route}. Let $v=\beta$, so $h=1/\gamma$. On a radial round trip, $q=\beta$ on the way out and $q=-\beta$ on the way back, so $g_A$ and $g_B$ both equal $\gamma(1-\beta)$ and then $\gamma(1+\beta)$. Bob spends half of his time on each leg, whereas Alice spends the fractions $(1+\beta)/2$ and $(1-\beta)/2$ of hers receiving what he sends on the two legs. Hence
\begin{equation}
\frac{A_A^\star}{A_B^\star}=1+\beta\,\frac{a(\gamma(1-\beta))-a(\gamma(1+\beta))}{a(\gamma(1-\beta))+a(\gamma(1+\beta))}<1+\beta.
\end{equation}
Now let $n\ge2$, and let Bob fly radially to a circle of radius $\rho$ around Alice, complete $N$ laps, and fly back. In her frame, the radial legs take $2\rho/\beta$ and the laps $2\pi\rho N/\beta$. On both clocks, the laps thus take up the fraction $\pi N/(1+\pi N)$ of the trip, which tends to one as $N\to\infty$. On the laps, $q=0$, so $g_A=1/\gamma$ and $g_B=\gamma$. For large $N$, the age ratio thus exceeds $\gamma^2$, because
\begin{equation}
\frac{A_A^\star}{A_B^\star}\to\frac{a(1/\gamma)}{a(\gamma)}=\gamma^2\,\frac{\log_2(1+s\gamma)}{\log_2(1+s/\gamma)}>\gamma^2.
\end{equation}

\begin{proof}[Proof of Theorem~\ref{thm:route}]
At constant speed, Bob's clock advances at the constant rate $h=1/\gamma$, so a uniformly random instant on it corresponds to a uniformly distributed $u$. Since $g_B=\gamma(1-q)$ and $|q|\le\beta$, $G_B$ lies between $\gamma(1-\beta)$ and $\gamma(1+\beta)$. Its mean is the midpoint $\gamma$, because the trajectory is closed.

We next show that $C_R$ and $a$ are strictly convex. They are positive multiples of $\phi$ and $1/\phi$ with $\phi(y)=y\ln(1+sy)$. With $x=sy$, we obtain $\phi''=s(2+x)/(1+x)^2>0$ and
\begin{equation}
2\phi'^2-\phi\phi''=2\ln^2(1+x)+\frac{2x^2+(2+3x)x\ln(1+x)}{(1+x)^2},
\end{equation}
which is positive as well, so $\phi$ and $1/\phi$ are strictly convex. For a strictly convex function $\psi$, Jensen's inequality and the chord bound give
\begin{equation}\label{eq:chord}
\psi(\gamma)\le\E\psi(G_B)\le\tfrac12\big[\psi(\gamma(1-\beta))+\psi(\gamma(1+\beta))\big].
\end{equation}
Equality on the left requires $G_B=\gamma$ a.s., i.e., $q=0$ a.e. Bob would then never leave Alice, which contradicts $v=\beta>0$. Equality on the right holds if and only if $G_B$ takes only the two extreme values, i.e., $|q|=\beta$ a.e., which means purely radial motion. With $\psi=C_R$ and $\psi=a$, this proves~\eqref{eq:route} and its equality cases. On the trips with $N$ laps, $G_B=\gamma$ except for a vanishing fraction of the time, so $\E\psi(G_B)\to\psi(\gamma)$ as $N\to\infty$, and both lower bounds are approached.
\end{proof}

\emph{Near light speed.} Section~\ref{sec:numerical} compares the radial trip with the long orbit, i.e., the two bounds in each row of~\eqref{eq:route}. The rate ratio satisfies
\begin{equation}
\frac{C_R(\gamma(1-\beta))+C_R(\gamma(1+\beta))}{2C_R(\gamma)}\le\frac{2+\beta+\beta^2}{2},
\end{equation}
because $\ln(1+(1-\beta)s\gamma)\le\ln(1+s\gamma)$ and, by Bernoulli's inequality, $\ln(1+(1+\beta)s\gamma)\le(1+\beta)\ln(1+s\gamma)$. It is thus below two at any speed and SNR. As $\beta\to1$, $\gamma(1+\beta)\sim2\gamma$ and $\gamma(1-\beta)\sim1/(2\gamma)$. Hence $C_R(\gamma(1-\beta))/C_R(\gamma)\to0$ and $C_R(\gamma(1+\beta))/C_R(\gamma)\to2$, so the rate ratio tends to one. The age ratio diverges as
\begin{equation}
\frac{C_R(\gamma)}{2C_R(\gamma(1-\beta))}+\frac{C_R(\gamma)}{2C_R(\gamma(1+\beta))}\sim\frac{2\gamma^3\ln(s\gamma)}{s},
\end{equation}
because the second term tends to $1/4$, $C_R(\gamma)\sim B\gamma\log_2(s\gamma)$, and $C_R(\gamma(1-\beta))\sim Bs/(4\gamma^2\ln2)$.

\end{document}